\documentclass[%
  reprint,
  amsmath,amssymb,
  aps,
  superscriptaddress,
]{revtex4-2}

\usepackage{graphicx}
\usepackage{dcolumn}

\usepackage{amsthm, mathtools, amsfonts, amssymb}
\usepackage{bbm}
\usepackage{braket}
\usepackage{newtxtext,newtxmath}
\usepackage{bm}
\mathtoolsset{showonlyrefs}

\usepackage[table]{xcolor}
\usepackage{tcolorbox}

\usepackage[colorlinks=true,citecolor=teal,linkcolor=teal,urlcolor=teal]{hyperref}

\usepackage{algpseudocode}

\usepackage{tikz-cd}
\usetikzlibrary{backgrounds}

\usepackage{indentfirst}
\usepackage{enumitem}
\usepackage{ulem}
\usepackage{makecell}
\usepackage{booktabs}
\usepackage{multirow}
\usepackage{ragged2e}
\usepackage{cleveref}
\usepackage{csquotes}
\usepackage{nicefrac}

\makeatletter
\long\def\@makecaption#1#2{%
 \vskip\abovecaptionskip
 {\justifying\noindent #1.\ #2\par}%
 \vskip\belowcaptionskip
}
\makeatother

\newcommand{\iu}{i}
\newcommand{\wt}{\operatorname{wt}}
\newcommand{\FF}{\mathbb{F}}
\newcommand{\CZ}{CZ}
\newcommand{\sgate}{S}

\theoremstyle{definition}
\newtheorem{definition}{Definition}

\newtheorem{theorem}[definition]{Theorem}
\newtheorem{lemma}[definition]{Lemma}
\newtheorem{proposition}[definition]{Proposition}
\newtheorem{corollary}[definition]{Corollary}

\newtheorem{example}[definition]{Example}

\crefname{equation}{Eq.}{Eqs.}
\crefname{figure}{Figure}{Figures}
\crefname{section}{Sec.}{Secs.}
\crefname{tabular}{Tab.}{Tabs.}
\crefname{table}{Table}{Tables}
\crefname{lemma}{Lemma}{Lemmata}
\crefname{theorem}{Theorem}{Theorems}
\crefname{example}{Example}{Examples}
\crefname{proposition}{Proposition}{Propositions}
\crefname{definition}{Definition}{Definitions}
\crefname{corollary}{Corollary}{Corollaries}
\crefname{appendix}{App.}{Apps.}

\Crefname{equation}{Equation}{Equations}
\Crefname{figure}{Figure}{Figures}
\Crefname{section}{Section}{Sections}
\Crefname{tabular}{Tab.}{Tabs.}
\Crefname{table}{Table}{Tables}
\Crefname{lemma}{Lemma}{Lemmata}
\Crefname{theorem}{Theorem}{Theorems}
\Crefname{example}{Example}{Examples}
\Crefname{proposition}{Proposition}{Propositions}
\Crefname{definition}{Definition}{Definitions}
\Crefname{corollary}{Corollary}{Corollaries}
\Crefname{appendix}{Appendix}{Appendices}

\renewcommand{\emph}[1]{\textit{#1}}

\newcommand{\fu}{Dahlem Center for Complex Quantum Systems, Freie Universit{\"a}t Berlin, 14195 Berlin, Germany}

\begin{document}

\title{Optimality of CSS codes with transversal non-Clifford gates under full logical action}

\author{Eric J. Kuehnke}
\email{eric.kuehnke@fu-berlin.de}
\affiliation{\fu}
\author{Jens Eisert}
\affiliation{\fu}

\date{\today}

\begin{abstract}
    Transversal gates implement logical operations through independent single-qubit gates, so errors cannot spread between physical qubits during the operation.
    We identify when the search for Pauli stabilizer codes with transversal non-Clifford gates can be restricted to Calderbank-Shor-Steane (CSS) codes.
    To formalize this, we introduce a full logical action condition which is fulfilled when non-Pauli transversal actions collectively involve all encoded qubits, independently of the logical basis.
    Then, we prove that every non-decomposable stabilizer code of distance at least two with full logical action and a physically non-Clifford transversal gate has a CSS counterpart.
    This counterpart uses the same numbers of physical and logical qubits, has at least the original distance, and retains every original transversal logical action.
    The construction uses a diagonal-Clifford transformation in a suitable local basis where every transversal non-Clifford action has a physical representative that is diagonal up to Pauli operators.
    In a suitable logical Clifford basis, the induced gates have the same form.
    Even under the full logical action condition, we show that diagonal-Clifford transformations can still reduce the maximum stabilizer generator weight.
    When non-Pauli transversal action involves only part of the logical space, we construct a code that supports a transversal non-Clifford gate and has greater distance than any CSS code with the same qubit counts.
\end{abstract}
\maketitle

\section{Introduction}

Scalable quantum computing that goes beyond near-term applications will eventually have to
resort to fully fault-tolerant architectures protecting fragile quantum information against unwanted noise \cite{Roads,MindTheGaps,RevModPhys.87.307,GottesmanNewReview}.
To implement fault-tolerant quantum computation, information is encoded in \emph{quantum error-correcting codes} (QECCs), most often in so-called stabilizer codes~\cite{gottesman1997stabilizercodesquantumerror}.
With quantum memory experiments establishing the possibility of doing so in practice~\cite{googleai2024quantum} and ever new and improved codes being discovered~\cite{gu2026qgpuparallellogicquantum,panteleev2022asymptoticallygoodquantumlocally,Bravyi2024highthresholdlowoverhead}, much research now also focuses on protocols to perform logical computations inside QECCs both theoretically~\cite{kuehnke2025hardwaretailoredlogicalcliffordcircuits,sayginel2025faulttolerant,Zhou_2025,Zhu2025nonclifford} and experimentally~\cite{Bluvstein2023logicalquantum,wang2024faulttolerantonebit,Lacroix_2025}.
Recent results establish fault-tolerant universal computation with constant space overhead and polylogarithmic time overhead~\cite{Tamiya2026FaultTolerant}.
However, translating such asymptotic guarantees into practical implementations remains a resource and engineering challenge.

One way to reduce this overhead is to complement more comprehensive protocols with transversal logical gates.
The literature uses several related notions of transversality.
Broader models of fault-tolerant logical gates include constant-depth circuits of bounded-range gates, as studied for topological stabilizer codes~\cite{Bravyi2013classification}.
In this work, we use ``transversal'' to mean a tensor product of potentially different single-qubit unitaries.
Transversal gates have the distinct advantage of being easy to implement and yet powerful in implementing logical gates.
In particular, those made from single-qubit unitaries do not require any two-qubit gates.
By their structure, they also provide guarantees on circuit distance and fault tolerance.
Under the standard circuit fault model, a tensor product of single-qubit unitaries does not propagate an error from one physical qubit to another, and is therefore fault-tolerant~\cite{Gottesman1998thesis}.
These advantages motivate research focused on constructing codes that support transversal gates~\cite{Bravyi2012magicstate} or finding them for previously known codes~\cite{Webster2023transversaldiagonal,campsmoreno2026transversalgatesquantumcss,bauer2026findingdiagonallogicalgates}.

However, by the \emph{Eastin-Knill} theorem it is not possible for a non-trivial QECC to possess transversal gates that implement universal computation~\cite{Eastin_2009}.
Recent no-go results also exclude a full logical Clifford group on more than one encoded qubit when the physical gates are products of single-qubit Cliffords~\cite{Chakraborty2026nogotheorem}.
Moreover, a stabilizer code that corrects any single-qubit erasure cannot even support a transversal gate set that is universal for reversible classical computation~\cite{newman2017limitationstransversalcomputationquantum}.
On non-trivial stabilizer codes, logical actions of transversal gates are also shown to be within the Clifford hierarchy~\cite{Jochym_O_Connor_2018,anderson2014classificationtransversalgatesqubit}.
Ref.~\cite{Rengaswamy_2020} shows that for a non-degenerate stabilizer code with a physical transversal gate with a $T$- or $T^\dagger$-gate on each qubit, there exists a \emph{Calderbank-Shor-Steane} 
(CSS) code with parameters at least as good that supports the same physical gate.
In practice, this establishes the optimality of CSS codes for transversal $T$-gates in the non-degenerate case.

General stabilizer codes can achieve parameters beyond those attainable by CSS codes. Does this advantage persist when the code must also support useful transversal logical gates?
To answer this, we introduce the \emph{transversal-logical} qubit number $k^\text{tl}$, which counts the logical qubits involved in non-Pauli actions of transversal gates, independently of the logical basis.
For a stabilizer code that encodes $k$ logical qubits, the \emph{full logical action} condition is $k=k^\text{tl}$.
For example, the \emph{smallest interesting color code}~\cite{campbell_the_smallest_interesting_2016,Bluvstein2023logicalquantum} with parameters $\llbracket 8,3,2\rrbracket$ realizes a logical $CCZ$ gate by physical $T$ and $T^\dagger$ operations.
This single gate already gives $k^\text{tl}=3=k$.
Fully addressable transversal $T$ gates~\cite{lin2026asymptoticallygoodquantumcodes} also give $k^\text{tl}=k$.
In this work, we show that every non-decomposable stabilizer code of distance $d\geq 2$ that admits a physically non-Clifford transversal gate and satisfies the full logical action condition has a CSS counterpart with the same $n$ and $k$, distance at least $d$, and every transversal logical action of the original code.
Under these conditions, we can thus restrict the search for codes with fixed $n$ and $k$ to CSS codes that meet a target distance and support the desired transversal logical gates, making use of the many methods that exist for CSS codes.
We also construct an example with $k^\text{tl}<k$ whose transversal logical non-Clifford gate coexists with a distance beyond what is achievable for CSS codes at the same $n$ and $k$.

\begin{figure*}[t]
    \centering
    \includegraphics[width=\linewidth]{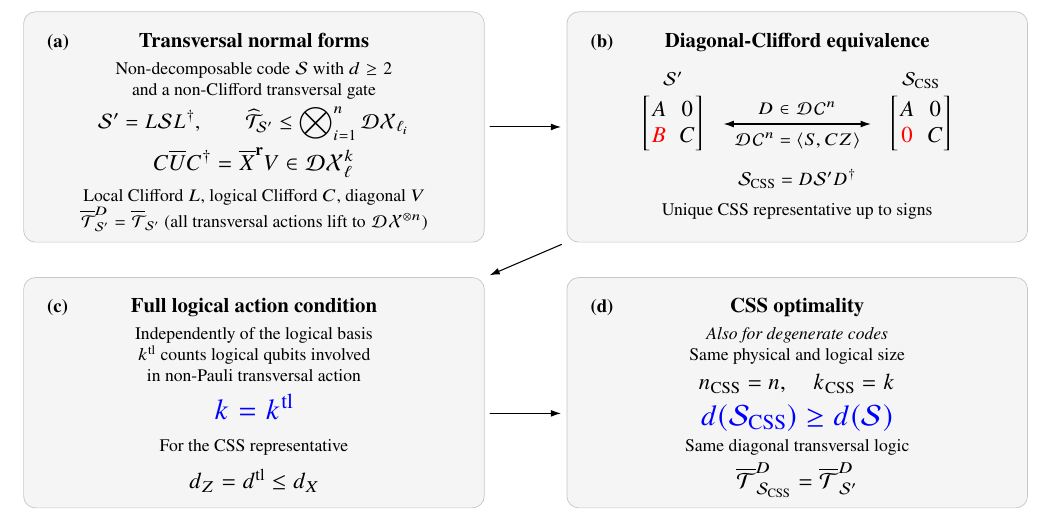}
    \caption{
    CSS optimality under full logical action.
    \textbf{(a)} For a non-decomposable $d\geq2$ code with a physical transversal non-Clifford gate, every transversal logical action has a representative that is diagonal up to Pauli factors in a common local Clifford basis.
    The logical actions have the same form in a suitable logical Clifford basis (see \cref{cor:clean_diagonal_basis,thm:logical_action}).
    \textbf{(b)} Diagonal-Clifford reduction gives a CSS representative that is unique up to stabilizer signs (see \cref{prop:css_reduction,prop:css_reduction_unique}).
    \textbf{(c)} The number $k^\text{tl}$ counts the logical qubits involved in non-Pauli transversal action.
    When $k=k^\text{tl}$, the CSS representative satisfies $d_Z=d^\text{tl}\leq d_X$ (see \cref{prop:ktl_dtl_well_defined,prop:dtl_ktl_diagonal_transformation,prop:dz=dtl}).
    \textbf{(d)} For a $d\geq2$ code with full logical action, CSS reduction preserves $n$, $k$, and the diagonal transversal logical actions, and gives distance at least $d$.
    In the basis of (a), this retains every original transversal logical action (see \cref{thm:css_optimality_k_ktl,cor:css_optimality_diagonal_codes}).
    The single-headed arrows trace the central argument of this work:
    for a code $\mathcal{S}$, we adjust the physical basis to obtain $\mathcal{S}'$ in (a) which we then transform to a CSS code $\mathcal{S}_\text{CSS}$ by a diagonal-Clifford transformation in (b).
    If the original code $\mathcal{S}$, or equivalently $\mathcal{S}'$ or $\mathcal{S}_\text{CSS}$, fulfills the full logical action condition $k=k^\text{tl}$ in (c), we show in (d) that the distance of the CSS code $\mathcal{S}_\text{CSS}$ is at least as big as the distance of $\mathcal{S}$.
    }
    \label{fig:summary}
\end{figure*}

The rest of this work is structured as follows:
we review stabilizer codes and introduce our notation in \cref{sec:preliminaries}.
\Cref{sec:dge} presents the central tool of this work: the diagonal-Clifford transformation.
This transformation relates each stabilizer code to a CSS representative that is unique up to stabilizer signs.
\Cref{sec:transversal_gates} is the main part of this work.
First, for $d\geq2$ codes, we construct a finite projective lift of the transversal logical group and show that the code factors off qubits that support order-three transversal gates in this lift.
For non-decomposable codes with a physical transversal non-Clifford gate, we can show that this gives a local basis in which every transversal logical action has a representative that is diagonal up to Pauli factors.
We then introduce $k^\text{tl}$ and prove the main optimality result.
This is the core framework of this work and is also summarized in \cref{fig:summary}.
In \cref{sec:improving}, we provide an example of how the diagonal-Clifford transformation can be used to improve the sparsity of a code even when its parameters are bounded by its CSS representative by our optimality statement.
In \cref{sec:discussion}, we summarize the results of this work, show how it relates to other methods, and 
discuss further directions for research.

\section{Preliminaries} \label{sec:preliminaries}

In this section, we provide the necessary mathematical foundations for the rest of the work.
Let $\mathcal{P}^n=\{\pm1,\pm\iu\}\times\{I, X, Y, Z\}^{\otimes n}$ be the $n$-qubit Pauli operators.
Modulo phase, we write a Pauli operator $P$ as $X^\mathbf{r}Z^\mathbf{s}$ with $\mathbf{r},\mathbf{s}\in \FF_2^n$.
The Clifford hierarchy is defined recursively by
\begin{align}
    \mathcal{C}^n_l = \{U \mid U P U^\dagger \in \mathcal{C}^n_{l-1},\forall P\in \mathcal{P}^n \},
\end{align}
where the recursion is started with $\mathcal{C}^n_1=\mathcal{P}^n$.
For a given element of the Clifford hierarchy $U$, let $\mathcal{CH}(U)$ be the smallest integer $\ell$ such that $U\in\mathcal C^n_\ell$ is true.
A group of particular interest inside the Clifford hierarchy is the group of single-qubit Pauli-$X$ gates and small-angle $Z$ rotations
\begin{align}
    \mathcal{DX}_\ell=\left\langle X, Z(2^{-(\ell-1)}\pi)\right\rangle\text{ with } Z(\theta)=\operatorname{diag}\left(1, \exp\left(\theta\iu\right)\right).
\end{align}
Modulo global phase, every group contained in a finite level of the single-qubit Clifford hierarchy is Clifford-conjugate to a subgroup of either the single-qubit Clifford group or $\mathcal{DX}_\ell$~\cite{Anderson_2024}.
Additionally, we consider the group $\mathcal{DX}=\{X^a Z(\theta)\mid a\in\{0,1\},\theta\in\mathbb{R}\}$ of Pauli-$X$ operators and continuous Pauli-$Z$ rotations.
The group $\mathcal{DX}_l$ can also easily be extended to the group of diagonal gates in $n$-qubit Clifford hierarchy and Pauli-$X$ gates
\begin{align}
    \mathcal{DX}_{\ell}^{n}
    =
    \left\{
        X^{\mathbf a}D
        \;\middle|\;
        \mathbf a\in\mathbb F_2^n,\;
        D\in\mathcal C_{\ell}^{n}\text{ diagonal}
    \right\} \subset\mathcal C_\ell^n.
\end{align}
Write $\mathcal{C}^n_2=\mathcal{C}^n$ for the familiar Clifford group.
It turns out that quantum circuits consisting only of Clifford gates can be efficiently classically simulated which is readily apparent by the symplectic representation of the Clifford group.
Therein, a Clifford unitary $U\in\mathcal{C}^n_2$ is represented by a $2n\times 2n$ matrix $A$ whose entries are given by how $U$ transforms Pauli operators
\begin{align}
    \begin{pmatrix}
        A^{xx} & A^{xz} \\
        A^{zx} & A^{zz} \\
    \end{pmatrix} : X^\mathbf{r}Z^\mathbf{s} \mapsto
    X^{A^{xx}\mathbf{r}+A^{xz}\mathbf{s}}
    Z^{A^{zx}\mathbf{r}+A^{zz}\mathbf{s}},
\end{align}
where the representation is modulo Pauli operators and phases~\cite{Dehaene_2003}.

A stabilizer code $\mathcal{S}\subset \mathcal{P}^n$ is an abelian subgroup of the Pauli group not containing $-I$ and is generated by a minimal set of stabilizer generators $G=\{P_1,\ldots,P_{n-k}\}$ with $\langle G\rangle = \mathcal{S}$.
It is called decomposable if the qubits admit a bipartition into $A,B\neq\emptyset$ such that $\mathcal{S}=\mathcal{S}_A\otimes \mathcal{S}_B$, where $\mathcal{S}_A$ and $\mathcal{S}_B$ are stabilizer groups on $A$ and $B$, respectively.
The $2^k$-dimensional common $+1$-eigenspace of all stabilizers is called the code space where $k$ depends on the number of independent stabilizer generators.
Note that we work projectively with Pauli operators and do not differentiate between stabilizer codes related by Pauli conjugation.
The group of physical logical Pauli representatives $\mathcal{N}(\mathcal{S})\subset\mathcal{P}^n$ is the group-theoretic normalizer of the stabilizer group in the Pauli group.
Importantly, this includes the stabilizer itself in addition to operators that do not have a trivial action on the code space.
This group can be identified with the $k$-qubit Pauli operators whose action they represent on the code space, namely $\mathcal{N}(\mathcal{S}) / \mathcal{S}= \langle\overline{X}_1, \overline{Z}_1, \ldots, \overline{X}_k,\overline{Z}_k\rangle$.
Note that there is much freedom in choosing which logical $k$-qubit operator is represented by which physical $n$-qubit Pauli.
The distance of a code
\begin{align}
    d=\min_{P\in \mathcal{N}(\mathcal{S}) \setminus \mathcal{S}} \wt(P)
\end{align}
is given by the element of minimum weight of $\mathcal{N}(\mathcal{S})$ that has a non-trivial action on the code space.
We always assume $k>0$ when discussing code distance.
Furthermore, denote $\rho_\mathcal{S}$ for the map between a code-preserving operation to its logical action in the chosen basis. 

The code parameters are written $\llbracket n,k,d\rrbracket$.
To avoid ambiguity, we will sometimes denote the distance of a code $\mathcal{S}$ as $d(\mathcal S)$ to distinguish it from the distance $d(\mathcal{S}')$ of a different code $\mathcal{S}'$ and use analogous notation for different quantities.
A stabilizer code is called degenerate if
\begin{align}
    d > \varpi=\min_{S\in \mathcal{S} \setminus \{I\}}\wt(S),
\end{align}
that is, if there are nonidentity stabilizers of weight less than the distance.

CSS codes are a particularly important class of stabilizer codes.
Therein, stabilizer generators are either purely $X$-type, or purely $Z$-type $\mathcal{S}=\langle S^{(Z)}_1,\ldots,S^{(X)}_1,\ldots \rangle$.
We arrange the stabilizer generators of $X$- and $Z$-type as the rows of matrices $H^{(X)}$ and $H^{(Z)}$ to obtain the parity-check matrices of the corresponding classical codes and define $H_X$ and $H_Z$ as their row spans, respectively.
If clear from context, we also use the parity-check matrices $H^{(X)}$ and $H^{(Z)}$ to represent their row span, that is, the space of the supports of $X$- and $Z$-type stabilizers.
This yields a canonical choice of representatives of the logical Pauli operators where every logical Pauli-$X$ and -$Z$ operator has a representative consisting of only physical Pauli-$X$ or -$Z$ operators, respectively.
Based on this, we can consider the $X$-distance of a CSS code
\begin{align}
    d_X = \min_{\mathbf{x}\in H_Z^\perp \setminus H_X} \wt(\mathbf{x})
\end{align}
and the $Z$-distance is defined analogously.
It turns out that for CSS codes, we have $d=\min (d_X,d_Z)$.
For CSS codes, we write $\varpi_X$ for the minimum weight of a nonidentity $X$-type stabilizer
\begin{align}
    \varpi_X=\min_{\mathbf{x}\in H_X\setminus\{0\}} \wt(\mathbf{x})
\end{align}
and similarly for $\varpi_Z$.
It is easy to see that a CSS code is degenerate if and only if $\min(\varpi_X, \varpi_Z)<\min(d_X, d_Z)$.

Whereas $\varpi$, $\varpi_X$, and $\varpi_Z$ give the minimum ($X$-, $Z$-, or general) stabilizer weight, for practical implementations of stabilizer codes, it is actually more important to consider the maximum weights of stabilizer generators.
Given a generating set $G$ of a stabilizer code $\mathcal{S}=\langle G\rangle$, we define
\begin{align}
    \omega(G) \coloneqq \max_{S\in G}\wt (S),\quad\omega  \coloneqq \min_{\langle G \rangle = \mathcal{S}}\omega(G).
\end{align}
At the same time, we define $q(G)$ as the largest number of generators in $G$ that act on one qubit
\begin{align}
    q(G)=\max_i |\{S\in G|i\in\operatorname{supp}(S)\}|,\quad q=\min_{\langle G \rangle = \mathcal{S}}q(G).
\end{align}
Similarly, for a CSS code, we may consider $\omega_X$ and $\omega_Z$ by looking at the weights of generators of the $X$- and $Z$-stabilizers, respectively, or $q_X$ and $q_Z$ by checking their support on physical qubits.
We find $\omega=\max(\omega_X,\omega_Z)$ and $\max(q_X, q_Z)\leq q\leq q_X+q_Z$.
An infinite family of stabilizer codes $\{\mathcal{S}_i\}_{i=1,\ldots}$ is a family of 
\emph{quantum low-density parity-check} 
(qLDPC) codes if there exists a constant $C$ such that, for every $i$, there is a generating set $G_i$ of $\mathcal{S}_i$ with
\begin{align}
    \max\left(\omega(G_i),q(G_i)\right)\leq C,
\end{align}
where $C$ is also called the \emph{sparsity} of the code.
Often, a single code is also called a qLDPC code if it admits a generating set $G$ with a small value of $\max(\omega(G),q(G))$.

\subsection{Diagonal-Clifford transformation} \label{sec:dge}

One of the most important concepts in this work is the diagonal-Clifford transformation.
Diagonal-Clifford transformations are of the form
\begin{align}
    \mathcal{DC}^n=\{U\in \mathcal{C}^n\mid U \text{ diagonal}\} = \langle \sgate,\CZ\rangle
\end{align}
and we will use them to transform stabilizer codes.
Note that we could also include Pauli-$X$ gates in this definition and obtain $\mathcal{DX}_2^n$.
However, transformations by Pauli operators change only the sign of stabilizers and are therefore excluded for simplicity.
To the best of our knowledge, the following was first stated in App.~C of Ref.~\cite{Webster2023transversaldiagonal}.
For completeness, we will restate and prove it now.
\begin{proposition}[Proposition C.1 of Ref.~\cite{Webster2023transversaldiagonal}, CSS reduction] \label[proposition]{prop:css_reduction}
    Given an arbitrary $\llbracket n,k,d\rrbracket$ stabilizer code with stabilizer group $\mathcal{S}$, there exists a diagonal-Clifford transformation $D\in\mathcal{DC}^n$ such that $D\mathcal{S}D^\dagger$ is the stabilizer group of an $\llbracket n,k,d'\rrbracket$ CSS code.
\end{proposition}
\begin{proof}
    Consider the symplectic representation of the diagonal Clifford transformation $D$ which is fully characterized by a symmetric matrix $M$.
    Arranging the stabilizer generators in a matrix, we can formulate the matrix equation
    \begin{align}
        \left(\begin{matrix}
            1 & 0 \\ M & 1
        \end{matrix}\right)
        \left(
        \begin{matrix}
            A & 0 \\ B & C
        \end{matrix}
        \right) = \left(\begin{matrix}A & 0 \\ 0 & C\end{matrix}\right)
    \end{align}
    where $A$ and $B$ are the $X$- and $Z$-parts of the $X$- or mixed stabilizers of $\mathcal{S}$, and $C$ contains the pure $Z$-stabilizers, if any, shared by the two codes since they commute with the diagonal transformation.
    From there, we obtain the matrix equation $MA=B$.
    Without loss of generality, we may assume that $A$ has full rank since otherwise we can column reduce $A$ to have full rank and enlarge $C$.
    Additionally, we have $A^T B = B^TA$ since stabilizers must commute.
    This is sufficient for the existence of a symmetric $M$ that solves this matrix equation~\cite{prokip_2017}.
\end{proof}
\Cref{prop:css_reduction} provides a way to reduce any stabilizer code to a CSS code.
Let us show that this CSS code is unique up to signs.
\begin{proposition}[Uniqueness of the CSS reduction] \label[proposition]{prop:css_reduction_unique}
    Given an arbitrary stabilizer code with stabilizer group $\mathcal{S}$,
    the CSS code obtained by \cref{prop:css_reduction} is unique up to signs.
\end{proposition}
\begin{proof}
    Consider the two CSS codes $\{H^{(X)}_1, H^{(Z)}_1\}$ and $\{H^{(X)}_2, H^{(Z)}_2\}$ obtained by a diagonal transformation from the same stabilizer group.
    Since both codes are related by diagonal Clifford and, possibly, row operations, we find that $\operatorname{span}H^{(X)}_1 = \operatorname{span}H^{(X)}_2=:\operatorname{span}H^{(X)}$.
    Now consider the $Z$-type stabilizers $H^{(Z)}_1$ and $H^{(Z)}_2$.
    Since $Z$-operators are invariant under diagonal-Clifford transformations and their span is invariant under row operations, we have $\operatorname{span}H^{(Z)}_1 = \operatorname{span}H^{(Z)}_2=:\operatorname{span}H^{(Z)}$.
\end{proof}
\Cref{prop:css_reduction_unique} establishes the CSS code obtained by a CSS reduction as unique up to signs, which lets us unambiguously analyze it.
In fact, when a code has two diagonal Clifford transformations $D$ and $D'$ which perform the CSS reduction to the same signed CSS stabilizer code, then the transformation $D'D^\dagger$ preserves the code space of the obtained CSS code.
Thus, $D'D^\dagger$ is either a valid logical transformation or a Clifford stabilizer of the Pauli stabilizer code.

The main innovation of this work is to investigate which properties of a code are preserved or altered under this CSS reduction.
From the start, it is clear that both $n$ and $k$ are, by definition, not changed by the transformation.
The distance, however, can change; let us make this more concrete.
We start by considering when the distance cannot be increased, which will serve as a fundamental lemma for the later parts of this work.
\begin{lemma}[A pure-$Z$ distance bound] \label[lemma]{lem:increasing_d}
    Given a CSS code with $d=d_Z \leq d_X$, for any $D\in\mathcal{DC}^n$, the code $D^\dagger\mathcal{S}D$ has distance $\leq d=d_Z$.
\end{lemma}
\begin{proof}
    By assumption, there is a non-trivial logical operator with weight $d_Z$ which commutes 
    with any diagonal operation $D$.
    Therefore, it is also a logical operator of the transformed code and bounds the distance.
\end{proof}
\Cref{lem:increasing_d} addresses the central fact that Pauli-$Z$ operators are not changed by diagonal transformations.

Now, we investigate when the distance can be decreased.
\begin{proposition}[Distance decrease under diagonal Cliffords] \label[proposition]{prop:decreasing_d}
    Given an arbitrary CSS code $\mathcal{S}$ with parameters $\llbracket n,k,d \rrbracket$, consider a stabilizer code $D\mathcal{S}D^\dagger$ where $D\in\mathcal{DC}^n$ with parameters $\llbracket n,k,d' \rrbracket$.
    If $\varpi_X \geq d$, then $d'\geq d$ for all diagonal transformations.
    If $\varpi_X < d$, then there exists a diagonal transformation such that $d'\leq\varpi_X$.
\end{proposition}
\begin{proof}
    First, consider $\varpi_X \geq d$:
    Then, any non-trivial logical Pauli operator $\overline{P}$ of the stabilizer code $\mathcal{S}$ has an $X$-weight of either zero or at least $d$.
    In both cases, the operator $D\overline{P}D^\dagger$ will have weight at least $d$ since, in the case of zero $X$-support, $\overline{P}$ commutes with $D$ or, in the other case, the $X$-support stays unchanged.
    Now, assume $\varpi_X < d$:
    For some $X$-stabilizer of weight $\varpi_X$, consider the product with a logical Pauli-$Z$ operator, resulting in a representative of a logical operator with mixed support denoted as $\overline{P}$.
    Construct $D$ by $\CZ$-gates between a qubit of the $X$-support of $\overline{P}$ and all other qubits of the $Z$-support of $\overline{P}$.
    Conjugation cancels the $Z$ component on each target.
    Any remaining $Z$ component lies on the control, which is already in the $X$-support.
    The code $D\mathcal{S}D^\dagger$ has distance at most $\varpi_X$ since $D\overline{P}D^\dagger$ is a weight $\varpi_X$ non-trivial logical operator of it.
\end{proof}
\Cref{prop:decreasing_d} considers if and how it is possible to decrease the distance of a CSS code using diagonal transformations.
Importantly, we find that the distance of non-degenerate CSS codes cannot be decreased using diagonal Clifford transformations.
In the diagonal-Clifford orbit of a non-degenerate CSS code, the unique CSS code thus attains the minimum distance achievable in it.

In the next section, we will consider codes with transversal non-Clifford gates and analyze their behavior under diagonal Clifford transformations to obtain general classification results.

\section{Results} \label{sec:transversal_gates}

First, let us define the precise notion of transversality that we will make use of.
In this work, we consider an operation on the physical qubits of a stabilizer code transversal if it is a tensor product of single-qubit gates.
That is,
\begin{align}
    U = \bigotimes_{i=1}^n U_i,
\end{align}
where $U_i\in\operatorname{U}(2)$ are potentially different single-qubit unitaries and we denote $\operatorname{pr}_i(U)=U_i$ and similarly for sets of qubits.
In the literature, many other and more relaxed notions of transversality are present; we will consider possible generalizations of our work to them in the outlook.
The group of transversal operations supported on a code $\mathcal{S}$ is given by
\begin{align}
    \mathcal{T}_\mathcal{S} = \left\{U=\bigotimes_{i=1}^n U_i\mid U\Pi = \Pi U, U_i\in\operatorname{U}(2)\right\},
\end{align}
where $\Pi$ is the code projector.
Note that, even modulo global phases, the order of $\mathcal{T}_\mathcal{S}$ does not have to be finite as we demonstrate with an example.

\begin{example}[Continuous transversal identities] \label[example]{eg:weight_two_stabilizer}
    For any stabilizer code $\mathcal{S}$ with some $Z_i Z_j\in\mathcal{S}$ where $i\neq j$, we find $Z_i(\theta)Z_j(-\theta)\in\mathcal{T}_\mathcal{S}$ for all $\theta$.
    For example, this includes the nine-qubit Shor code and the rotated surface code~\cite{shor1995schemereducing,Tomita2014lowdistancesurfacecodes}.
\end{example}

Furthermore, we denote the group of transversally implementable actions as $\overline{\mathcal{T}}_\mathcal{S}=\{\overline{U}_1,\ldots\}$.
For example, if $\mathcal{S}$ encodes $k$ logical qubits, then all Pauli operators on $k$ qubits are contained in $\overline{\mathcal{T}}_\mathcal{S}$.

\subsection{Canonical basis for transversal logic}

First, we consider the physical form of transversal gates.
A fundamental result that is partially present in the literature~\cite{zeng2007transversalityversusuniversalityadditive,wirthmueller2011automorphismsstabilizercodes,anderson2014classificationtransversalgatesqubit} is the following.
\begin{theorem}[Physical basis for transversal logic] \label[theorem]{thm:basis_for_diagonal_actions}
    For any stabilizer code $\mathcal{S}$ with $d\geq 2$, there exists a local Clifford basis change to a stabilizer code $\mathcal{S}'$ that has a group $\hat{\mathcal{T}}_{\mathcal{S}'}\supset\mathcal{S}'$ with $\rho_{\mathcal{S}'}(\hat{\mathcal{T}}_{\mathcal{S}'})=\overline{\mathcal{T}}_{\mathcal{S}'}$ such that
    \begin{align}
        \hat{\mathcal{T}}_{\mathcal{S}'}\leq\bigotimes_{i=1}^n G_i, \quad G_i=
        \begin{cases}
            \mathcal{C}^1 \text{ or }\\
            \mathcal{DX}_{\ell_i}
        \end{cases},
    \end{align}
    where $\ell_i<\infty$ for each qubit $i$ and every unitary group is considered projectively.
\end{theorem}
\begin{proof}
    The condition $d\geq 2$ implies that for any qubit there is some stabilizer that acts on it.
    Additionally, if the code splits off Bell state vector factors, fix a physical basis on these qubits such that $\mathcal{S}=\mathcal{S}_r\otimes\langle XX,ZZ\rangle^{\otimes b}$ and proceed with the reduced code $\mathcal{S}_r$.
    Theorem 3 in Ref.~\cite{wirthmueller2011automorphismsstabilizercodes} then applies: for every remaining physical qubit, the projection is contained in either the octahedral group or one of the infinite dihedral groups.
    The octahedral group is the projective one-qubit Clifford group.
    For each qubit assigned a dihedral group, choose a single-qubit Clifford transformation mapping it to $\mathcal{DX}$.
    Denote the resulting reduced code by $\mathcal{S}'$ and its number of physical qubits by $n$.
    Let $J$ be the set of coordinates assigned $\mathcal{DX}$.
    Hence, we have
    \begin{align}
    \mathcal{T}_{\mathcal{S}'}\leq\bigotimes_{i=1}^n G_i,
    \qquad
    G_i=
    \begin{cases}
        \mathcal{C}^1, & i\notin J,\\
        \mathcal{DX}, & i\in J.
    \end{cases}
    \end{align}
    This fixes one physical basis for the entire transversal group.
    We now show that every logical action has a representative whose factors on $J$ lie in finite levels of the Clifford hierarchy.

    Inside the proof of the Eastin-Knill theorem~\cite{Eastin_2009}, it is established that the group of transversally implementable logical actions $\overline{\mathcal{T}}_{\mathcal{S}'}$ is finite.
    Thus, choose a finite set of generators $G=\{\overline{U}_1,\ldots,\overline{U}_m\}$ with $\langle G\rangle =\overline{\mathcal{T}}_{\mathcal{S}'}$.
    For each generator, choose a physical representative and write it as $C_jD_j$, where $C_j$ is local Clifford with factors in $\{I,X\}$ on $J$, and $D_j$ is diagonal and supported on $J$.
    Since $C_jD_j$ preserves the codespace, $D_j$ maps it to another stabilizer codespace.
    We adapt the argument of Proposition~4 of Ref.~\cite{anderson2014classificationtransversalgatesqubit} to construct a dyadic replacement for $D_j$ supported on $J$.
    Let $\Pi$ be the source code projector and $\Pi'=D_j\Pi D_j^\dagger$ the target code projector.
    Up to a common phase, the diagonal entry of $D_j$ at $x$ is $e^{2\pi i F(x)}$, where 
    \begin{align}
    F(x)=\sum_{i\in J}\theta_i x_i 
    \end{align}
    and the single-qubit phases $\theta_i$ are measured in turns.
    Let $H$ be the binary vector space of bit flips induced by the $X$ and $Y$ factors of the source stabilizers.
    For a supported basis string $x$, meaning $\Pi_{x,x}\ne0$, and any $h\in H$, a stabilizer $S$ with flip $h$ satisfies $S\Pi=\Pi$, so $\Pi_{x\oplus h,x}$ is nonzero.
    Nonzero entries of a stabilizer projector have fourth-root phases because a stabilizer connecting the two strings relates the entry to a diagonal entry.
    Comparing the entries of $\Pi$ and $\Pi'$ at $(x\oplus h,x)$ gives $F(x\oplus h)-F(x)\in\tfrac14\mathbb{Z}$.

    As $h$ runs through $H$, a bit that some $h$ flips takes both values equally often.
    Every other bit is fixed on the code because its $Z_i$ commutes with the stabilizers and therefore acts as a scalar by $d\geq2$.
    Thus the average of $F(x\oplus h)$ over $H$ is independent of $x$ and differs from $F(x)$ by a multiple of $1/(4|H|)$, so each relative phase $F(x)-F(x_0)$ is a multiple of $1/N$, where $N=4|H|$ and $x_0$ is a fixed supported string.

    To reproduce these relative phases, we choose angles $\alpha_i$ on $J$ satisfying
    \begin{align}
        \sum_{i\in J}(x_i-x_{0,i})\alpha_i=F(x)-F(x_0)
    \end{align}
    for every supported $x$.
    The original angles provide a real solution, and all coefficients and right-hand sides are rational, so row reduction gives a rational solution.
    Write a common denominator of these rational angles as $2^a b$, with $b$ odd.
    Since $N$ is a power of two and $b$ is odd, some multiple $t$ of $b$ satisfies $t\equiv1\pmod{N}$.
    Multiplying the rational angles by $t$ makes them dyadic and preserves all relative phases modulo one turn.
    The resulting gate is supported on $J$ and agrees with $D_j$ on the entire source codespace up to a single global phase.
    Consequently, we obtain representatives $\hat{U}_j=U_{j,1}\otimes\dots\otimes U_{j,n}$ with $\rho_{\mathcal{S}'}(\hat{U}_j)=\overline{U}_j$, where $U_{j,i}\in\mathcal{C}^1$ for $i\notin J$ and $U_{j,i}\in\mathcal{DX}_{\ell_{i,j}}$ for $i\in J$.
    For $i\in J$, define $\ell_i=\max_{1\leq j\leq m}\{\ell_{i,j}\}$.

    Finally, set $\hat{\mathcal{T}}_{\mathcal{S}'}=\langle\hat{U}_1,\ldots,\hat{U}_m,\mathcal{S}'\rangle$.
    Since the stabilizers are Pauli operators, this group is contained in the product of the finite projective groups $\mathcal{C}^1$ on $i\notin J$ and $\mathcal{DX}_{\ell_i}$ on $i\in J$.
    It is therefore finite, and by construction $\rho_{\mathcal{S}'}(\hat{\mathcal{T}}_{\mathcal{S}'})=\overline{\mathcal{T}}_{\mathcal{S}'}$.
    Restore any previously removed Bell state vector factors by extending the representatives by identities and adjoining their Pauli stabilizers.
    These factors have $k=0$ and contribute no logical actions, so the resulting group has the required properties for the full code.
\end{proof}

\Cref{thm:basis_for_diagonal_actions} establishes the existence of the local physical basis that we will use throughout much of the following.
Note that, while $\hat{\mathcal{T}}_\mathcal{S}$ must be a group that includes representatives for every logical action, it can contain additional physical representatives of the logical identity.
This is particularly interesting for codes whose transversal logical actions are all Pauli and that admit non-Pauli transversal stabilizers.
\Cref{eg:weight_two_stabilizer} illustrates how such stabilizers arise.

\Cref{thm:basis_for_diagonal_actions} also hints at two different ``types'' of transversal logic happening on different physical qubits.
The two parts are the Clifford part $\mathcal{C}^1$ and the potentially non-Clifford part $\mathcal{DX}_{\ell_i}$, which is diagonal up to Pauli-$X$ factors.
Now, we want to split off the ``true'' Clifford logic from the non-Clifford contribution that is of interest in this work.
We do this by first decomposing the group $\hat{\mathcal{T}}_\mathcal{S}$ and then the stabilizer code $\mathcal{S}$.
\begin{lemma}[Sylow decomposition of transversal gates] \label[lemma]{lem:sylow_subgroups}
    Let $\hat{\mathcal{T}}_\mathcal{S}$ be the finite projective physical lift obtained in \cref{thm:basis_for_diagonal_actions}.
    There exists
    \begin{align}
        A\in\operatorname{Syl}_2(\hat{\mathcal{T}}_\mathcal{S})\text{ and } B\in\operatorname{Syl}_3(\hat{\mathcal{T}}_\mathcal{S})
    \end{align}
    such that $\mathcal{S}\leq A$, $\hat{\mathcal{T}}_\mathcal{S}=\langle A,B\rangle$, $\operatorname{supp}(A)=[n]$, and $\operatorname{pr}_i(B)=1$ for every $i$ with $G_i=\mathcal{DX}_{\ell_i}$.
    In particular, $B$ is a 3-group of local Clifford operators.
\end{lemma}
\begin{proof}
    We have $|\hat{\mathcal{T}}_\mathcal{S}|=2^{m_1}3^{m_2}$ and since $\mathcal{S}$ is a 2-subgroup it is contained in some Sylow 2-subgroup $A$.
    For $d\geq 2$, we must have $\operatorname{supp}(\mathcal S)=[n]$ and hence $\operatorname{supp}(A)=[n]$.
    Now, choose any Sylow 3-subgroup $B$ and we have $\hat{\mathcal{T}}_\mathcal{S}=\langle A,B\rangle$.
    On a $\mathcal{DX}_{\ell_i}$ coordinate, $\operatorname{pr}_i(B)$ is simultaneously a 2- and 3-subgroup and thus trivial.
    On the other coordinates $i$, the Clifford coordinates, $\operatorname{pr}_i(B)$ has order at most three.
    Therefore, $B$ embeds in a product of copies of the single-qubit Clifford group.
\end{proof}
Next, we show that for any non-trivial $\operatorname{supp}(B)$, we can split off the non-diagonalizable Clifford logic of order three.
\begin{theorem}[Splitting off order-three support]\label[theorem]{thm:logic_code_splitting}
    For a stabilizer code $\mathcal{S}$, consider a non-trivial $B$ from \cref{lem:sylow_subgroups}.
    Let $J=\operatorname{supp}(B)$.
    Then we have
    \begin{align}
        \mathcal{S}=\mathcal{S}^{J^C}\otimes\mathcal{S}^J
    \end{align}
    where $\mathcal{S}^J$ is only supported on qubits $J$ and $\mathcal{S}^{J^C}$ only on qubits $J^C=[n]\setminus J$.
\end{theorem}
\begin{proof}
    Work with the symplectic representation $R_L$ of $L\in B\leq \hat{\mathcal{T}}_\mathcal{S}$.
    We have on $\FF_2^{2\times 2}\ni R_{L,j}=\mathbbm{1}$ or $\mathbbm{1}+R_{L,j}+R_{L,j}^2=0$ for the symplectic representation $R_{L,j}$ of the local factor of $L$ for each qubit $j\in J$, since each local factor has either order three or one.
    Then, define $P_L\in\FF_2^{2n\times 2n}$ with $(P_L)_j=\mathbbm{1}+R_{L,j}+R_{L,j}^2$ and we find $P_L=\operatorname{pr}_{\operatorname{supp}(L)^C}$.
    For generators $L_1,\ldots,L_r$ whose support necessarily covers $J$, consider $P=P_{L_1}\dots P_{L_r}=\operatorname{pr}_{J^C}$.
    Therefore, for any stabilizer $s$ in binary representation, we find $Ps$ is a stabilizer with $\operatorname{supp}(Ps)\subset J^C$ and $Ps+s$ is a stabilizer with $\operatorname{supp}(Ps+s)\subset J$.
\end{proof}
The order-three support-splitting principle also independently appears in Ref.~\cite[Lemma~13]{koh2026achievinglimitsautomorphismgates} for transversal physical Clifford
operators. 

Based on the previous results, let us define a type of code.
\begin{definition}[Transversal-diagonal code] \label[definition]{def:transversal_diagonal_code}
    For a stabilizer code $\mathcal{S}$, define the groups
    \begin{align}
        \hat{\mathcal{T}}_\mathcal{S}^D:= \mathcal{DX}^{\otimes n} \bigcap \mathcal{T}_\mathcal{S},\text{ with }\rho_\mathcal{S}(\hat{\mathcal{T}}_\mathcal{S}^D)=\overline{\mathcal{T}}_\mathcal{S}^D.
    \end{align}
    A transversal-diagonal code is a stabilizer code where $\smash{\overline{\mathcal{T}}_\mathcal{S}^D=\overline{\mathcal{T}}_\mathcal{S}}$.
\end{definition}
We will also say ``codes according to \cref{def:transversal_diagonal_code}'' when talking about transversal-diagonal codes.
The following establishes the significance of the definition.
\begin{corollary}[A diagonal basis for transversal logic] \label[corollary]{cor:clean_diagonal_basis}
    Any non-decomposable stabilizer code $\mathcal{S}$ with $d\geq 2$ whose physical transversal group $\mathcal{T}_\mathcal{S}$ contains a non-Clifford gate is local-Clifford equivalent to a transversal-diagonal code (see \cref{def:transversal_diagonal_code}).
\end{corollary}
\begin{proof}
    Choose Sylow subgroups $A$ and $B$ from \cref{lem:sylow_subgroups}, where $B$ acts trivially on every $\mathcal{DX}$-type coordinate.
    In the basis constructed in the proof of \cref{thm:basis_for_diagonal_actions}, the assumed non-Clifford gate in the full physical transversal group has a non-Clifford single-qubit factor on a $\mathcal{DX}$ coordinate, so $B$ acts trivially on that coordinate.
    Since the code is non-decomposable, \cref{thm:logic_code_splitting} implies that $\operatorname{supp}(B)=\emptyset$.
    From there it follows that every remaining Clifford coordinate from \cref{thm:basis_for_diagonal_actions} is local-Clifford equivalent to $\mathcal{DX}_2$ or a subgroup thereof since there are no order-three elements present.
    Therefore, local-Clifford transformations can be used to obtain a code $\mathcal{S}'$ for which $\hat{\mathcal{T}}_{\mathcal{S}'}\leq \hat{\mathcal{T}}_{\mathcal{S}'}^D$ and thus $\smash{\overline{\mathcal{T}}_{\mathcal{S}'}^D=\overline{\mathcal{T}}_{\mathcal{S}'}}$.
\end{proof}

Based on \cref{cor:clean_diagonal_basis}, in the following we will mostly analyze the properties of $\hat{\mathcal{T}}_\mathcal{S}^D$ knowing that non-Clifford transversal elements enforce the generality of the diagonal physical basis for a non-decomposable code.
However, if there are no non-Clifford elements, this is not necessarily the case;
in fact, many codes possess a transversal Clifford group and \cref{eg:logical_loss} illustrates a situation where this distinction is important.
Furthermore, note that \cref{def:transversal_diagonal_code} also applies to trivial stabilizer codes ($d=1$).
For a $d=1$ code $\mathcal{S}$ with a continuous $Z$-rotation, the group $\overline{\mathcal{T}}_\mathcal{S}^D$ is potentially infinitely large.
This may seem to be a fundamental obstruction to analyzing transversal gates.
After all $d=1$ codes allow for transversal continuous logical actions.
However, it turns out that this can be completely avoided (see \cref{eg:d=1_code} for more details).

A local Clifford basis change as in \cref{cor:clean_diagonal_basis} can take a CSS code out of CSS form, as the following example shows.
\begin{example}[A non-CSS transversal-diagonal basis]
    Consider the stabilizer group $\mathcal{S}_\text{RM}$ of the $\llbracket 15,1,3\rrbracket$ Reed--Muller code~\cite{Bravyi2005universalquantumcomputation}.
    Define the code
    \begin{align}
    \mathcal{S}=CX_{1,16}\left(\mathcal{S}_\text{RM}\otimes H^{\otimes 15}\mathcal{S}_\text{RM} H^{\otimes 15}\right)CX_{1,16},
    \end{align}
    or, in words, two instances of $\mathcal{S}_\text{RM}$ where one is in the Pauli-$X$ basis and they are entangled by a $CX$-gate between the first qubits of the two code blocks.
    We find that $\mathcal{S}$ is a CSS code and possesses a transversal non-Clifford gate $T^{\otimes 15}\otimes (HTH)^{\otimes 15}$.
    A transversal-diagonal code is obtained by $\mathcal{S}'=(I^{\otimes 15}\otimes H^{\otimes 15})\mathcal{S}(I^{\otimes 15}\otimes H^{\otimes 15})$, with a transversal gate $T^{\otimes 30}$ but it is not a CSS code.
\end{example}

Note that \cref{cor:clean_diagonal_basis} considers the case of transversal gates that are non-Clifford on the physical level.
This includes codes that, for example, do not support any transversal logical non-Pauli gates but have transversal non-Pauli stabilizers (recall for example the codes with weight-two Pauli-$Z$ stabilizers in \cref{eg:weight_two_stabilizer}).

\subsection{Logical actions on transversal-diagonal codes}

To analyze how codes with transversal gates behave under diagonal transformation, we make use of the following, which extends Ref.~\cite[App.~C]{Webster2023transversaldiagonal}.
\begin{lemma}[Preservation of diagonal transversal logic] \label[lemma]{lem:preserving_transversal_gates}
    For any stabilizer code $\mathcal{S}$, consider any diagonal transformation $D\in\mathcal{DC}^n$ to obtain the stabilizer code $\mathcal{S}'=D\mathcal{S}D^\dagger$.
    Then, $\overline{\mathcal{T}}_{\mathcal{S}'}^D=\overline{\mathcal{T}}_{\mathcal{S}}^D$ and the groups $\hat{\mathcal{T}}_{\mathcal{S}'}^D$ and $\hat{\mathcal{T}}_{\mathcal{S}}^D$ are equivalent up to Pauli-$Z$ operators.
\end{lemma}
\begin{proof}
    Consider $\overline{U}\in\overline{\mathcal{T}}_\mathcal{S}^D$ with representative $U\in\hat{\mathcal{T}}_\mathcal{S}^D$.
    We find $DUD^\dagger = UZ^\mathbf{a}\in\hat{\mathcal{T}}_{\mathcal{S}'}^D$ since $U\in\mathcal{DX}^{\otimes n}$ and its logical action stays the same and thus $\overline{U}\in\overline{\mathcal{T}}_{\mathcal{S}'}^D$.
\end{proof}
\Cref{lem:preserving_transversal_gates} serves as an important cornerstone of this work.
It is easy to see that the equality extends to $\overline{\mathcal{T}}{_\mathcal{S}}$ if both the original code $\mathcal{S}$ and the transformed code $D^\dagger\mathcal{S}D$ adhere to \cref{def:transversal_diagonal_code}.
The reason why this does not hold in general is best illustrated with an example.
\begin{example}[The Steane code under diagonal conjugation] \label[example]{eg:logical_loss}
    Consider the seven-qubit Steane code $\mathcal{S}'$.
    It has one $X$-type stabilizer and one $Z$-type stabilizer on each of the supports $\{1,3,5,7\}$, $\{2,3,6,7\}$, and $\{4,5,6,7\}$.
    Now, define
    \begin{align}
        \mathcal{S}=\CZ_{1,2}\mathcal{S}'\CZ_{1,2}.
    \end{align}
    Hence $\mathcal{S}'$ and $\mathcal{S}$ are related by a diagonal transformation.
    Every transversal gate on $\mathcal{S}$ lies in $\mathcal{DX}^{\otimes 7}$~\cite{steane_logical_note}, so $\mathcal{S}$ is transversal-diagonal.
    However, $\mathcal{S}'$ is not since it has transversal gates $\hat{\mathcal{T}}_{\mathcal{S}'}\geq\langle S^{\otimes 7}, H^{\otimes 7}\rangle$ and thus $\overline{\mathcal{T}}_{\mathcal{S}'}\neq\overline{\mathcal{T}}_{\mathcal{S}}$.
\end{example}
The mathematical reason behind this example is that $\mathcal{DX}_2^1\leq\mathcal{C}^1$ and that general Clifford operations do not commute (even up to Pauli operators) with a diagonal Clifford transformation.
Basically, a transversal $S$-gate can either belong to the class of transversal diagonal logic or transversal Clifford logic (see \cref{lem:sylow_subgroups}).

Note that in \cref{lem:preserving_transversal_gates} we also did not exclude trivial stabilizer codes.
We illustrate why this is not a problem with an example.
\begin{example}[Distance-one codes in a diagonal-Clifford orbit] \label[example]{eg:d=1_code}
    Consider a $d=1$ stabilizer code $\mathcal{S}$ and any diagonal transformation $D\in\mathcal{DC}^n$ to obtain the code $\mathcal{S}'=D^\dagger\mathcal{S}D$ with distance $d\geq2$.
    If $\mathcal{S}$ has an arbitrarily large group $\overline{\mathcal{T}}^D_\mathcal{S}$, then by \cref{lem:preserving_transversal_gates} so would the transformed code $\mathcal{S}'$, which cannot be.
    Similarly, the weight-one physical Pauli operator with non-trivial logical action of $\mathcal{S}$ cannot be a Pauli-$Z$ since this would mean that $\mathcal{S}'$ would also have distance one because it commutes with the diagonal transformation.
    More generally, the group $\overline{\mathcal{T}}_\mathcal{S}$ of a distance-one code is infinite, but the requirement that there is a distance-two code $\mathcal{S}'=D^\dagger\mathcal{S}D$ reachable by a diagonal transformation $D\in\mathcal{DC}^n$ implies that the size of $\overline{\mathcal{T}}^D_\mathcal{S}$ is upper-bounded.
\end{example}

Later, we will use \cref{lem:preserving_transversal_gates} in combination with \cref{prop:css_reduction} to obtain CSS codes with the same diagonal transversal gates  up to Pauli operators as general stabilizer codes.
Before that, we will more closely consider the logical actions that can be implemented by transversal gates on stabilizer codes. 
For completeness, let us restate the following standard observation.
\begin{lemma}[Hierarchy descent lemma] \label[lemma]{lem:hierarchy_descent}
    If a physical operator $U\in\mathcal C_l^n$ preserves a $d\geq 2$ stabilizer codespace, then $\rho_\mathcal{S}(U)\in\mathcal C^k_l$.
\end{lemma}
\begin{proof}
    Consider a physical operator $U\in\mathcal C_l^n$ and its logical action $\smash{\overline{U}=\rho_\mathcal{S}(U)}$.
    The proof is by induction on $l$. For $l=1$, $U$ is a physical Pauli inducing a logical Pauli action $\overline{U}$.
    Then, for a logical Pauli operator $\overline{P}$ and a representative $P\in\rho_\mathcal{S}^{-1}(\overline{P})$, we have $Q=UPU^\dagger\in\mathcal C^n_{l-1}$ by assumption.
    By induction, we find $\smash{\overline{Q}=\overline{U}\overline{P}\overline{U}^\dagger\in\mathcal C^k_{l-1}}$.
    Since this holds for every logical Pauli, $\overline{U}\in\mathcal C^k_l$.
\end{proof}
Of course, \cref{lem:hierarchy_descent} also holds for transversal gates.
Additionally, it is important to note that the logical hierarchy level is only upper-bounded by the physical level.
Consider for example both Pauli and non-Pauli transversal stabilizers and also see \cref{eg:weight_two_stabilizer}.
Now, let us more concretely characterize the logical action of transversal gates.
\begin{theorem}[Logical normal form for diagonal transversal gates] \label[theorem]{thm:logical_action}
    For any $d\geq2$ stabilizer code $\mathcal{S}$, there exist a logical Clifford $C\in\mathcal{C}^k$ and a finite $l$ such that
    \begin{align}
        C\overline{\mathcal{T}}^D_\mathcal{S}C^\dagger\leq \mathcal{DX}_l^k.
    \end{align}
    Thus, there is a logical basis change to a code $\mathcal{S}'$ with $\overline{\mathcal{T}}_{\mathcal{S}'}^D\leq \mathcal{DX}_l^k$, where for all $\overline{Z}$ there exists $\mathbf{s}\in\FF^n_2$ such that $\rho_{\mathcal{S}'}(Z^\mathbf{s})=\overline{Z}$.
\end{theorem}
\begin{proof}
Using the dyadic replacement argument in the proof of \cref{thm:basis_for_diagonal_actions}, we choose representatives with single-qubit factors in $\mathcal{DX}_{\ell_i}$ on $\mathcal{S}$ and transport them to its CSS reduction $\mathcal{S}'$ by \cref{lem:preserving_transversal_gates}.
Choose the canonical CSS logical Pauli basis, and let $C\in\mathcal C^k$ be the corresponding logical basis change.
For $\overline U\in\overline{\mathcal T}_{\mathcal S}^D$, choose a physical representative $ U\in\hat{\mathcal T}_{\mathcal S'}^D$.
Every logical Pauli-$Z$ has a pure $Z$-type representative $Z^\mathbf{s}$, and since every local $\mathcal{DX}$ operator conjugates $Z$ to $\pm Z$, we have $UZ^\mathbf{s}U^\dagger=(-1)^{a_\mathbf{s}}Z^\mathbf{s}$.
We may perform this for a generating set of logical Pauli-$Z$ operators.
Since the commutation relations are preserved by the representation, we find $\overline{U}=X^\mathbf{r}V$ for diagonal $V$.
Since the original code has $d\geq 2$, by \cref{thm:basis_for_diagonal_actions,lem:hierarchy_descent}, we have $\overline{U}\in\mathcal C_\ell^k$ (note that multiplication by a Pauli preserves the Clifford hierarchy level) for a single finite $\ell$ which works for all logical actions of the transversal gates.
Finally, the diagonal transformation used for CSS reduction leaves pure $Z$-type operators unchanged.
Thus, the corresponding logical Pauli-$Z$ operators of the original code also have pure $Z$-type representatives.
\end{proof}
\Cref{thm:logical_action} implies a (non-unique) normal form logical basis for a stabilizer code, similar to what \cref{thm:basis_for_diagonal_actions} provides on the physical level.
Importantly, for a CSS code with a physical basis according to \cref{cor:clean_diagonal_basis}, the canonical basis choice, where logical Pauli-$Z$ and -$X$ operators have representatives made only from physical Pauli-$Z$ and -$X$ operators, respectively, is admissible.
For codes according to \cref{def:transversal_diagonal_code}, the situation is even simpler.
\begin{corollary}[Logical basis for transversal-diagonal codes] \label[corollary]{cor:logical_basis}
    For a $d\geq 2$ stabilizer code $\mathcal{S}$ according to \cref{def:transversal_diagonal_code},
    there is a logical basis such that $\overline{\mathcal{T}}_\mathcal{S}\leq \mathcal{DX}_l^k$ and for all $\overline{Z}$ there exists $\mathbf{s}\in\FF^n_2$ such that $\rho_\mathcal{S}(Z^\mathbf{s})=\overline{Z}$.
\end{corollary}
\begin{proof}
    See \cref{thm:logical_action}.
\end{proof}
Now, let us introduce some notation:
for a stabilizer code $\mathcal{S}$ with $\overline{\mathcal{T}}_\mathcal{S}^D$ in the logical basis of \cref{thm:logical_action}, consider
\begin{align}
    K^X_\mathcal{S}=\left\{\mathbf{r}\in\FF_2^k\mid X^\mathbf{r}UX^\mathbf{r}U^\dagger\propto I, \forall U\in\overline{\mathcal{T}}_\mathcal{S}^D \right\} \leq \FF_2^k.
\end{align}
The group $K_\mathcal{S}^X$ contains the binary representations of all logical Pauli-$X$ operators that do merely commute or anticommute with all elements in $\overline{\mathcal{T}}_\mathcal{S}^D$.
We collect the labels of logical Pauli-$Z$ operators that commute with every $X^\mathbf{r}$ for $\mathbf{r}\in K_\mathcal{S}^X$ in the orthogonal complement
\begin{align}
    \FF_\mathcal{S}^Z=\left(K_\mathcal{S}^X\right)^\perp
\end{align}
and define the transversal-logical qubit number as
\begin{align}
    k^\text{tl} = \dim (\FF_\mathcal{S}^Z). \label{eq:ktl}
\end{align}
Furthermore, if $k^\text{tl}\neq 0$, we define the transversal-logic distance as
\begin{align}
    d^\text{tl} = \min \{\wt(\mathbf{s}')\mid \rho_\mathcal{S}(Z^{\mathbf{s}'})= Z^\mathbf{s},\mathbf{s}\in\FF_\mathcal{S}^Z \setminus \{0\}, \mathbf{s}'\in\FF_2^n\}.  \label{eq:dtl}
\end{align}
With the physical basis fixed, $k^\text{tl}$ and, when defined, $d^\text{tl}$ are independent of the logical basis, as shown in \cref{prop:ktl_dtl_well_defined}.

\begin{proposition}[Logical basis independence of the invariants] \label[proposition]{prop:ktl_dtl_well_defined}
    The quantities $k^\text{tl}$ and $d^\text{tl}$ of a stabilizer code $\mathcal{S}$ are identical for all logical bases according to \cref{thm:logical_action}.
\end{proposition}
\begin{proof}
    Define
    \begin{align}
        W_\mathcal{S}=\left\{\overline{P}\in\overline{\mathcal{P}}^k\mid \overline{P}\overline{U}\overline{P}\overline{U}^\dagger\propto I,\forall\overline{U}\in\overline{\mathcal{T}}_\mathcal{S}^D\right\}.
    \end{align}
    For any basis in accordance with \cref{thm:logical_action}, we find
    \begin{align}
        W_\mathcal{S}=\{X^\mathbf{r}Z^\mathbf{s}\mid\mathbf{r}\in K_\mathcal{S}^X,\mathbf{s}\in\FF_2^k\},
    \end{align}
    and hence $W^\perp_\mathcal{S}=\{Z^\mathbf{s}\mid\mathbf{s}\in\FF_\mathcal{S}^Z\}$ where $\perp$ is taken with respect to the symplectic commutation pairing on logical Paulis.
    From there, we find $k^\text{tl}=\dim W^\perp_\mathcal{S}=2k-\dim W_\mathcal{S}$ and the dimension of $W_\mathcal{S}$ is by definition basis-independent.
    Furthermore, $d^\text{tl}$ is the minimum physical weight of a purely Pauli-$Z$ representative of a non-trivial logical Pauli in the subgroup $W^\perp_\mathcal{S}$ and is independent of the logical basis.
    In fact, this extends the definition of $k^\text{tl}$ and $d^\text{tl}$ to logical bases beyond \cref{cor:logical_basis}.
\end{proof}

Let us briefly illustrate $k^\text{tl}$ and $d^\text{tl}$ with a small example.
\begin{example}[Transversal-logical invariants of the Reed--Muller code]
    Consider the $\llbracket 15,1,3\rrbracket$ Reed--Muller code $\mathcal{S}_\text{RM}$~\cite{Bravyi2005universalquantumcomputation}.
    In the usual logical basis, the physical transversal gate $T^{\otimes 15}$ implements logical $T^\dagger$~\cite{Rengaswamy_2020}.
    Hence, we find
    \begin{align}
        K_{\mathcal S_\text{RM}}^X=\{0\},\text{ and }\FF_{\mathcal{S}_\text{RM}}^Z=\FF_2^1.
    \end{align}
    From there, we find $k^\text{tl}=1$ and $d^\text{tl}=3$, because the $Z$-distance of the code is three.
    By \cref{cor:clean_diagonal_basis}, it is also a transversal-diagonal code  (see \cref{def:transversal_diagonal_code}).
\end{example}

\subsection{Invariants and CSS optimality}

In this subsection, we analyze the properties and invariances of $k^\text{tl}$ and $d^\text{tl}$ more thoroughly.
First, let us connect these quantities to the diagonal-Clifford transformations.
\begin{proposition}[Invariants under diagonal-Clifford transformations] \label[proposition]{prop:dtl_ktl_diagonal_transformation}
    For a non-trivial stabilizer code $\mathcal{S}$, both $d^\text{tl}$ and $k^\text{tl}$ are invariant under a diagonal Clifford transformation by $D\in\mathcal{DC}^n$.
\end{proposition}
\begin{proof}
    The proof is trivial since $d^\text{tl}$ is defined in terms of physical Pauli-$Z$ operators and $k^\text{tl}$ is a quantity on the logical level, which is unaffected by \cref{lem:preserving_transversal_gates}.
\end{proof}
\Cref{prop:dtl_ktl_diagonal_transformation} is very similar to \cref{lem:preserving_transversal_gates}.
Importantly, with \cref{prop:css_reduction} establishing that any stabilizer code can be mapped to a CSS code by using diagonal transformations, this lets us analyze $d^\text{tl}$ and $k^\text{tl}$ for any code by considering the corresponding CSS code.
\begin{proposition}[Full logical action bounds the $Z$-distance] \label[proposition]{prop:dz=dtl}
    For a CSS stabilizer code $\mathcal{S}$, if $k=k^\text{tl}$, then we have $d_Z=d^\text{tl}\leq d_X$. 
\end{proposition}
\begin{proof}
    If $k=k^\text{tl}$, then $\FF_\mathcal{S}^Z=\FF^{k}_2$ and the definitions of $d^\text{tl}$ and $d_Z$ coincide.

    Now, consider a non-trivial logical Pauli-$X$ operator $\overline{P}$ whose physical representative $X^\mathbf{r}=P$ has weight $d_X=\wt(\mathbf{r})$.
    Since the logical $X$ label of $\overline P$ is nonzero and $K_\mathcal S^X=\{0\}$, there is some $\overline{\mathcal{T}}_\mathcal{S}^D\ni\overline{U}=\rho_\mathcal{S}(U)$ with $U\in\hat{\mathcal{T}}^D_\mathcal{S}$ such that $\overline{P}\overline{U}\overline{P}\overline{U}^\dagger\not\propto I$ and $Q=PUPU^\dagger$ is a transversal logical operator with $\wt(Q)\leq d_X$.
    Since $U\in\mathcal{DX}^{\otimes n}$, the physical operator $Q$ is diagonal since its Pauli-$X$ part commutes with $P$, recall $\mathcal{DX}=\mathcal{D}\cdot\mathcal{X}$, where $\mathcal{D}$ is the group of single-qubit diagonal gates and $\mathcal{X}=\{I, X\}$.
    Since $Q$ is diagonal and has a non-trivial logical action, we have $d_Z\leq\wt(Q)$, which can be seen by expanding $Q$ in physical Pauli-$Z$ operators and compressing to the code space: anticommuting terms vanish, and below weight $d_Z$ all remaining terms act as scalars.
    Hence, we obtain $d_Z\leq\wt(Q)\leq d_X$.
\end{proof}

Now, we combine our previous results to obtain the central results of this work.
\begin{theorem}[CSS optimality under full logical action] \label[theorem]{thm:css_optimality_k_ktl}
    Let $\mathcal{S}$ be a stabilizer code with parameters $\llbracket n,k,d(\mathcal{S})\rrbracket$, with a group of diagonal transversal gates $\overline{\mathcal{T}}_\mathcal{S}^D$, and a logical basis as in \cref{thm:logical_action}.
    If $k=k^\text{tl}$, there is a CSS code $\mathcal{S}_\text{CSS}$ with parameters $\llbracket n,k,d(\mathcal{S}_\text{CSS})\geq d\rrbracket$ that also implements $\overline{\mathcal{T}}_\mathcal{S}^D=\overline{\mathcal{T}}_{\mathcal{S}_\text{CSS}}^D$.
\end{theorem}
\begin{proof}
    Consider the CSS code $\mathcal{S}_\text{CSS}$ obtained by a diagonal transformation $D\in\mathcal{DC}^n$ (see \cref{prop:css_reduction}).
    By \cref{lem:preserving_transversal_gates}, we have $\overline{\mathcal{T}}_\mathcal{S}^D=\overline{\mathcal{T}}_{\mathcal{S}_\text{CSS}}^D$.
    By \cref{prop:dtl_ktl_diagonal_transformation}, we have $k^\text{tl}(\mathcal{S}_\text{CSS})=k^\text{tl}(\mathcal{S})=k$.
    Then, consider \cref{prop:dz=dtl} and \cref{lem:increasing_d} and the diagonal transformation $D^\dagger:\mathcal{S}_\text{CSS}\mapsto\mathcal{S}$:
    we have $d(\mathcal{S})\leq d(\mathcal{S}_\text{CSS})$, namely the distance of $\mathcal{S}_\text{CSS}$ cannot be increased by a diagonal transformation.
\end{proof}
Under full logical action, every stabilizer code has a CSS representative (obtained by \cref{prop:css_reduction}) with the same diagonal transversal logic and parameters at least as good.
With this being established, let us briefly state the following.
\begin{corollary} \label[corollary]{cor:css_optimality_diagonal_codes}
    Let $\mathcal{S}$ be a transversal-diagonal stabilizer code according to \cref{def:transversal_diagonal_code} with parameters $\llbracket n,k,d\geq 2\rrbracket$ and $k=k^\text{tl}$.
    Then, its CSS representative has parameters $\llbracket n,k,\geq d\rrbracket$ and realizes every transversal logical action of $\mathcal{S}$.
\end{corollary}
\begin{proof}
    See \cref{thm:css_optimality_k_ktl} and \cref{def:transversal_diagonal_code}.
\end{proof}
Hence, for $d\geq 2$ codes with $k=k^\text{tl}$ according to \cref{def:transversal_diagonal_code}, which with an appropriate basis change includes all non-decomposable codes with some non-Clifford transversal gate (recall \cref{cor:clean_diagonal_basis}), the resulting CSS code even implements all of its actions.

When the transversal action involves only part of the logical space, CSS reduction can decrease the distance.
The commutator argument in \cref{prop:dz=dtl} shows that every pure-$X$ representative whose logical $X$ label lies outside $K_{\mathcal{S}_\mathrm{CSS}}^X$ has weight at least $d_Z(\mathcal{S}_\mathrm{CSS})$.
CSS reduction preserves pure-$Z$ logical operators, so $d_Z(\mathcal{S}_\mathrm{CSS})\geq d(\mathcal{S})$.
Since the CSS distance is $\min(d_X,d_Z)$, the reduction decreases the distance exactly when a logical $X$ class with nonzero label in $K_{\mathcal{S}_\mathrm{CSS}}^X$ has a pure-$X$ representative of weight below $d(\mathcal{S})$.

A non-CSS code can even have greater distance than every CSS code with the same $n$ and $k$.
\begin{example}[A non-CSS parameter advantage] \label[example]{eg:rm_otimes_code_beat_css}
    Let $\mathcal{S}_\text{RM}$ be the $\llbracket 15,1,3\rrbracket$ Reed--Muller code~\cite{Bravyi2005universalquantumcomputation}.
    Further, consider the family of perfect quantum Hamming codes $\mathcal{S}_{\text{P}, l}$ with parameters $\llbracket (4^l-1)/3, (4^l-1)/3-2l,3\rrbracket$ for $l\geq 2$~\cite{gottesman1996pastingquantumcodes}.
    Both codes are non-decomposable:
    the Reed--Muller code cannot split because its pure-$X$ stabilizers cover all 15 qubits and every nonidentity one has weight eight, so two factors would need at least 16 qubits; and
    a split of the perfect Hamming block into lengths $n_1,n_2>0$ would require $(1+3n_1)(1+3n_2)$ syndromes, exceeding the available $1+3(n_1+n_2)$.
    Then, define the code family
    \begin{align}
        \mathcal{S}_l = CX_{15,16}(\mathcal{S}_\text{RM}\otimes\mathcal{S}_{\text{P}, l})CX_{15,16},
    \end{align}
    namely the product of the 15-qubit Reed--Muller code and the corresponding perfect quantum Hamming code entangled by a $CX$-gate.
    The $CX$-gate does not decrease the distance since a Pauli of weight below three pulls back to weight below three on each original block.
    It does not increase the distance because the $CX$-gate commutes with a weight-three logical Pauli-$Z$ on the Reed--Muller block.
    The gate joins the two non-decomposable blocks because separating the control and target would make two stabilizers anticommute on each side.
    Any other possible decomposition would imply that one of the original codes is decomposable, which is not the case.
    Hence, the code has parameters $\llbracket (4^l-1)/3+15, (4^l-1)/3-2l+1,3\rrbracket$, is non-decomposable, and has $k^\text{tl}\geq1$ because of the transversal non-Clifford gate $T^{\otimes 15}\otimes\mathbbm{1}$.
    The code $\mathcal S_9$ has parameters $\llbracket 87396,87364,3\rrbracket$.
    If $\mathcal S_9$ were a CSS code, \cref{lem:css_bound} would imply
    \begin{align}
    n\leq 2^{\lfloor 32/2\rfloor}+\left\lceil\frac{32}{2}\right\rceil-1=65551.
    \end{align}
    However, $87396>65551$, so no CSS code with these parameters (or even 
    larger distance) exists.
    Hence $\mathcal S_9$ is necessarily non-CSS and has $k^\text{tl}<k$, since full 
    logical action would yield a CSS code with the same $n$, $k$, and distance at least three by \cref{thm:css_optimality_k_ktl}.
\end{example}
Here, we establish that codes with transversal non-Clifford gates can in fact exceed CSS code bounds, as long as the logical action does not cover the full logical space.
\Cref{thm:css_optimality_k_ktl} covers the case where every logical qubit is included in some non-Pauli logic, namely $k=k^\text{tl}$.
Additionally, the transversal gate in \cref{eg:rm_otimes_code_beat_css} does not cover the full physical space.

Now, let us more closely consider the case of $k\neq k^\text{tl}$.
\begin{proposition}[Isolating the active logical qubits] \label[proposition]{prop:ktl_code}
    Let $\mathcal{S}$ be an $\llbracket n,k,d\rrbracket$ code with $k^\text{tl}>0$ and some $d^\text{tl}$.
    There exists a CSS code $\mathcal{S}'$ with parameters $\llbracket n,k^\text{tl}, d^\text{tl}\ge d\rrbracket$ and $k(\mathcal{S}')=k^\text{tl}(\mathcal{S}')$, retaining all non-Pauli actions of $\overline{\mathcal{T}}^D_\mathcal{S}$ on the remaining logical qubits, up to Pauli factors.
\end{proposition}
\begin{proof}
    Let $\mathcal{S}_\text{CSS}$ be the CSS reduction of $\mathcal{S}$ and $q=k^\text{tl}(\mathcal{S})=k^\text{tl}(\mathcal{S}_\mathrm{CSS})$.
    Choose a logical CSS basis such that $K_{\mathcal{S}_\text{CSS}}^X=\operatorname{span}(e_{q+1},\ldots,e_k)$.
    Next, find pure physical Pauli-$X$ representatives $\{X_{e_i}\}_i$ of $\{e_i\}_i$ and add them to the stabilizer generators to define the code $\mathcal{S}'=\langle \mathcal{S}_\text{CSS}, X_{q+1},\ldots,X_k\rangle$.
    The stabilizer code $\mathcal{S}'$ is CSS and encodes $q$ logical qubits.

    In the diagonal logical normal form (see \cref{thm:logical_action}), the definition of $K_{\mathcal{S}_\text{CSS}}^X$ implies that logical gates have the form $P\cdot(V\otimes \mathbbm{1}_{k-q})$, where $P$ is a Pauli operator on $k$ qubits and $V$ is a non-Pauli action on $q$ qubits.
    Thus, multiplying by suitable Paulis yields a transversal gate which preserves the codespace of $\mathcal{S}'$ and implements $V$. 
    Hence, the new code $\mathcal{S}'$ obtained by adding specific logical Pauli-$X$ operators as stabilizers retains every non-Pauli action $V$ and thus $k^\text{tl}(\mathcal{S}')=q$.

    By adding logical Pauli-$X$ operators to the stabilizer group, we remove some logical Pauli-$Z$ operators from the normalizer.
    The surviving ones are exactly those that commute 
    with the added $X$ stabilizers, namely those whose labels in $\mathcal{S}_\mathrm{CSS}$ lie in $\FF_{\mathcal{S}_\mathrm{CSS}}^Z=(K_{\mathcal{S}_\mathrm{CSS}}^X)^\perp$.
    The two codes have the same pure-$Z$ stabilizer subgroup, so $d_Z(\mathcal{S}')=d^\text{tl}(\mathcal{S}_\mathrm{CSS})$.
    Since CSS reduction preserves Pauli-$Z$ operators, $d_Z(\mathcal{S}')=d^\text{tl}\ge d(\mathcal{S})$ and \cref{prop:dz=dtl} yields $d(\mathcal{S}')=d^\text{tl}$.
\end{proof}
In \cref{prop:ktl_code}, we formalize the fact that we can isolate those logical qubits of a stabilizer code that are involved in transversal-diagonal logic.
Importantly, it allows us to indirectly apply \cref{thm:css_optimality_k_ktl} to codes with $k\neq k^\text{tl}$ to, for example, check parameter bounds of CSS codes.
In this sense, while codes with transversal non-Clifford gates can achieve better parameters than CSS codes, the logical subspace on which the transversal gates act is still limited.

\subsection{Non-degenerate codes}

The full logical action condition $k=k^{\mathrm{tl}}$ guarantees that CSS reduction does not decrease the code distance, irrespective of degeneracy.
Non-degeneracy provides another sufficient condition when every local factor of a transversal gate has the same hierarchy level $\ell\geq2$.
\begin{proposition}[CSS optimality for non-degenerate codes] \label[proposition]{prop:non_degenerate_code}
    Consider a CSS code $\mathcal{S}$ on $n$ qubits with distances $d=\min(d_X,d_Z)$ and with a transversal gate $U=\bigotimes_i U_i\in\hat{\mathcal{T}}_\mathcal{S}^D$ such that $\mathcal{CH}(U_i)=\ell$ for all qubits $i$ and some fixed $\ell\geq 2$.
    Then, every non-degenerate stabilizer code $\mathcal{S}'=D \mathcal{S}D^\dagger$ obtained by some diagonal Clifford transformation $D\in\mathcal{DC}^n$ has distance $d'\leq d$.
\end{proposition}
\begin{proof}
    If $d_Z\leq d_X$, the proof is finished by \cref{lem:increasing_d}.
    Hence assume $d_X<d_Z$.
    Let $X^\mathbf{r}$ be any physical representative of a logical Pauli-$X$ operator in the CSS code $\mathcal{S}$ with $\wt(X^\mathbf{r})=d_X$.
    Then, consider the diagonal operation $Q=X^\mathbf{r}UX^\mathbf{r}U^\dagger$ with $\wt(Q)= d_X$, and $Q$ has a trivial logical action because it is diagonal and $\wt(Q)=d_X<d_Z$ by the Pauli-$Z$ expansion argument of \cref{prop:dz=dtl}.
    By construction, we find $Q^{2^{\ell-2}}\propto Z ^\mathbf{r}$ and thus $Z^\mathbf{r}$ is a stabilizer of $\mathcal{S}$ and also $DZ^\mathbf{r}D^\dagger=Z^\mathbf{r}\in\mathcal{S}'$.
    Since we require $\mathcal{S}'$ to be non-degenerate, its distance is upper-bounded by the weight of its nonidentity stabilizers, in particular $Z^\mathbf{r}$, and thus $d'\leq d_X=\min(d_X,d_Z)=d$.
\end{proof}

For transversal gates with $U_i\in\{T,T^\dagger\}$ on every physical qubit, Ref.~\cite{Rengaswamy_2020} has previously established CSS optimality for non-degenerate stabilizer codes following a similar argument.
\Cref{prop:non_degenerate_code} extends this distance comparison to transversal gates with any common local hierarchy level $\ell\geq2$; the $T/T^\dagger$ case corresponds to $\ell=3$ in our convention.
Note that this non-degeneracy argument does not require $k=k^{\mathrm{tl}}$, whereas our CSS-optimality result under $k=k^{\mathrm{tl}}$ also applies to degenerate codes.

The same commutator argument also shows when a stronger separation between stabilizer and logical-operator weights implies $k=k^{\mathrm{tl}}$.
Under the assumptions of \cref{prop:non_degenerate_code}, consider a non-trivial logical Pauli-$X$ operator admitting a pure-$X$ representative $X^{\mathbf r}$ with $\wt(X^{\mathbf r})<\varpi_Z$, note the strict inequality used here.
Its commutator $Q$ preserves the codespace, so the identity above implies that $Z^{\mathbf r}\in\mathcal{N}(\mathcal{S})$.
The strict inequality excludes $Z^{\mathbf r}$ from the stabilizers, making it a non-trivial logical Pauli-$Z$ operator.
Thus the logical action of $X^{\mathbf r}$ cannot belong to $K_{\mathcal S}^{X}$.
Consequently, if every non-trivial logical Pauli-$X$ operator has a pure-$X$ representative of weight below $\varpi_Z$, then $K_{\mathcal S}^{X}=\{0\}$ and $k=k^{\mathrm{tl}}$.
In particular, for $k=1$ the inequality $\varpi_Z>d_X$ already suffices.
Ordinary non-degeneracy, defined by $\varpi\geq d$, does not guarantee this stronger separation, which is why \cref{prop:non_degenerate_code} remains applicable even when $k^{\mathrm{tl}}<k$.

\subsection{Examples of code optimization using diagonal-Clifford transformations} \label{sec:improving}
In this subsection, we investigate how the diagonal Clifford equivalence can be used to improve codes, also beyond their standard parameters.
First, let us provide an example of how the distance may be increased if $k\neq k^\text{tl}$.
\begin{example}[Distance improvement for a toric color code] \label[example]{eg:488torus}
    Let $\mathcal{S}_{L,M}$ be the $\llbracket 8LM,4,2\min(L,M)\rrbracket$ square-octagon color code obtained by encoding two toric codes on a periodic $L\times M$ square lattice into one $\llbracket 4,2,2\rrbracket$ block per edge, with $X$ and $Z$ checks exchanged in the second code~\cite{criger2016noisethreshold,Parrado_Rodr_guez_2022}.
    In the first layer, label the straight $M$- and $L$-direction loops $\overline{Z}_1$ and $\overline{Z}_4$, respectively, and in the second layer label them $\overline{Z}_2$ and $\overline{Z}_3$, assigning each length-$p$ loop the sign $(-1)^p$.
    Choose $\overline{X}_i$ on the same physical support as $\overline{Z}_{\pi(i)}$, where $\pi=(1\,3)(2\,4)$, so that conjugation by transversal $S$ multiplies $\overline{X}_i$ by its signed $Z$ partner, with one minus sign per occupied block.
    By the symmetries of the stabilizers, the code possesses a transversal gate $S^{\otimes 8LM}$ with
    \begin{align}
        \rho_{\mathcal{S}_{L,M}}\left(S^{\otimes 8LM}\right) = \CZ_{1,3} \CZ_{2,4}.
    \end{align}
    The minimum weights of representatives of its logical generators are 
    \begin{align}
        \min_{\overline{X}_1}\wt(\overline{X}_1)&=\min_{\overline{Z}_3}\wt(\overline{Z}_3)=2L, \\
        \min_{\overline{X}_2}\wt(\overline{X}_2)&=\min_{\overline{Z}_4}\wt(\overline{Z}_4)=2L, \\
        \min_{\overline{X}_3}\wt(\overline{X}_3)&=\min_{\overline{Z}_1}\wt(\overline{Z}_1)=2M,\text{ and}\\
        \min_{\overline{X}_4}\wt(\overline{X}_4)&=\min_{\overline{Z}_2}\wt(\overline{Z}_2)=2M.
    \end{align}
    Then, let us define $\mathcal{S}'_{L,M}=\langle\mathcal{S}_{L,M}, \overline{Z}_3, \overline{Z}_4\rangle$, namely the code obtained by adding two logical Pauli-$Z$ operators to the stabilizers.
    The transversal $S$-gate is preserved with a different logical action
    \begin{align}
        \rho_{\mathcal{S}_{L,M}'}\left(S^{\otimes 8LM}\right) = \mathbbm{1}.
    \end{align}
    With $L<M$, adding the checks cannot lower the distance below $2L$, and $\overline{X}_1$ still has weight $2L$.
    Additionally, any non-trivial logical $Z$ must go around the torus in the $M$ direction which requires at least weight $2M$.
    This is attained by the loop $\overline{Z}_1$, so the parameters are $\llbracket 8LM,2,d_X=2L,d_Z=2M\rrbracket$.
    For $8<L<M$, we also have $d_X<d_Z$ and by \cref{prop:488torus_distance} we may, with some appropriate diagonal transformation $D\in\mathcal{DC}^{8LM}$, obtain the non-CSS code $D\mathcal{S}'_{L,M}D^\dagger$ with parameters $\llbracket 8LM, 2, 2M\rrbracket$.
    However, in principle these parameters can also be achieved by a CSS code.
\end{example}
This example establishes the possibility of increasing the distance with a diagonal-Clifford transformation.
By \cref{thm:css_optimality_k_ktl}, its group of transversal gates is constrained to not act on the full logical qubit space; here, although applying a physical $S$ gate to every qubit preserves the code space, doing so has a trivial logical action.
Note, however, that the non-CSS code obtained in \cref{eg:488torus} does not violate any CSS code bounds and, in fact, there exist CSS codes which (at least) attain its parameters~\cite{Matsumoto2017twogilbert,matsumoto2017note}.

Diagonal-Clifford transformations also connect to the \emph{codeword-stabilized} (CWS) 
framework established in Ref.~\cite{cross2009codewordstabilized}.
In particular, conjugating the $X$-type stabilizers defined by a classical parity-check matrix $H$ by a diagonal Clifford represented by a symmetric matrix $A$ yields a stabilizer code with parity-check matrix $[H\mid HA]$, realizing an additive CWS code.
This representation has also been used to derive code constructions and distance bounds~\cite{Kovalev2011design}.
More recently, Ref.~\cite{aswanth2026liftingnkdbinarylinear} has established a sufficient condition under which a binary classical $[n,k,d]$ code encoded as $X$-stabilizers admits a diagonal-Clifford transformation yielding an $\llbracket n,k,d\rrbracket$ code, similar to our proof of \cref{lem:random_diagonal_distance}.

Diagonal-Clifford transformations can also affect the sparsity of stabilizer generating sets.
Whereas the $Z$-distance limits the distance achievable by a diagonal-Clifford transformation (recall \cref{lem:increasing_d}), the $X$-components of stabilizer generators give an obstruction to reducing the maximum generator weight and qubit support.
\begin{proposition}[An obstruction to sparsity improvement] \label[proposition]{prop:diagonal_generator_weight}
    Let $\mathcal{S}$ be a CSS stabilizer code and let $\mathcal{S}'=D\mathcal{S}D^\dagger$ for some diagonal Clifford $D\in\mathcal{DC}^n$.
    Every generating set of $\mathcal S'$ yields a generating set of the $X$-stabilizers of $\mathcal S$ with no larger maximum weight or qubit degree.
    In particular,
    \begin{align}
    \omega_X(\mathcal S) \leq \omega(\mathcal S'),\quad
    q_X(\mathcal S) &\leq q(\mathcal S'),
    \end{align}
    Consequently, if $\omega_X(\mathcal S)\geq\omega_Z(\mathcal S)$, then $\omega(\mathcal S')\geq\omega(\mathcal S)$.
\end{proposition}
\begin{proof}
    Let $G'=\{X^{\mathbf{r}_i}Z^{\mathbf{s}_i}\}_i$ generate $\mathcal{S}'$.
    Since diagonal-Clifford transformations leave $X$-components unchanged, the vectors $\mathbf{r}_i$ must span $H^{(X)}$, i.e., the $X$-stabilizer space of $\mathcal{S}$.
    Indeed, 
    \begin{align}
    \operatorname{supp}(X^{\mathbf r_i})
    \subseteq
    \operatorname{supp}(X^{\mathbf r_i}Z^{\mathbf s_i}),
    \end{align}
    so neither the maximum weight nor the number of generators touching a qubit increases.
    Thus $\omega_X(\mathcal S)\leq\omega(G')$ and $q_X(\mathcal S)\leq q(G')$ for every generating set $G'$, so minimizing the two right-hand sides separately proves the claimed inequalities.
    The final claim follows from $\omega(\mathcal S)=\max(\omega_X(\mathcal S),\omega_Z(\mathcal S))$.
\end{proof}

Now, let us give a concrete example that shows that the diagonal-Clifford equivalence can be used to improve the sparsity of a code, even under the condition $k=k^\text{tl}$.
\begin{example}[Sparsity improvement under full logical action] \label[example]{eg:sparsity_improvement}
    Let $\mathcal{S}_{RM}$ be the $\llbracket15,1,3\rrbracket$ Reed--Muller code~\cite{Bravyi2005universalquantumcomputation}.
    Choose an odd integer $m>18$ and consider the diagonal-Clifford equivalent stabilizer states
    \begin{align}
        \mathcal{A}=\langle X_jX_{j+1}, Z^{\otimes m}\rangle,
        \qquad
        \mathcal{A}'=\langle - Z_j X_{j-1}X_{j+1}\rangle,
    \end{align}
    with indices modulo $m$ (see \cref{lem:sparsity_auxiliary}).

    Now, let $CX_{1,16}$ be controlled on the first data qubit of the Reed--Muller code and targeted on the first auxiliary qubit and define
    \begin{align}
        \mathcal{S} = CX_{1,16}(\mathcal{S}_{RM} \otimes \mathcal{A}) CX_{1,16} \text{ and}\\
        \mathcal{S}' = CX_{1,16}(\mathcal{S}_{RM} \otimes \mathcal{A}') CX_{1,16},
    \end{align}
    which ensures that the codes are non-decomposable.
    Since conjugation by $CX$ preserves diagonality, these codes are also diagonal-Clifford equivalent.
    Every generating set of $\mathcal{S}$ must contain a check with component $Z^{\otimes m}$, so $\omega(\mathcal{S})\geq m$.
    For $\mathcal{S}'$, consider the generating set $G'$ built from 14 independent stabilizer generators of $\mathcal{S}_{RM}$ and the displayed generators of $\mathcal{A}'$ conjugated by $CX_{1,16}$.
    We find $\omega(G'),q(G')\leq 17$.
    Hence,
    \begin{align}
        \min_{\langle G\rangle=\mathcal{S}}\max\{\omega(G),q(G)\}>
        \min_{\langle G'\rangle=\mathcal{S}'}\max\{\omega(G'),q(G')\}
    \end{align}
    and the sparsity of the code is improved by the diagonal-Clifford transformation.
    Both codes have distance three, a transversal gate implementable by $T^{\otimes 15}\otimes I^{\otimes m}$, and $k^\text{tl}=1$.
\end{example}

This example shows that even under the condition $k=k^\text{tl}$ it can be worthwhile to consider non-CSS codes obtained by a diagonal-Clifford transformation. 
Here, passing to a non-CSS representative reduces $\omega$ and also the common bound of $\omega$ and $q$.
In \cref{app:add_sparsity}, we provide additional examples that showcase how diagonal-Clifford transformations can be used to improve sparsity.
In particular, \cref{prop:creating_qldpc_codes} shows that there exist non-qLDPC CSS codes which are diagonal-Clifford equivalent to qLDPC non-CSS codes, although the construction is impractical since it relies on the auxiliary state of \cref{eg:sparsity_improvement}.

\section{Discussion} \label{sec:discussion}

In this work, we have used diagonal-Clifford equivalence, together with physical and logical normal forms, to identify when restricting to CSS codes entails no loss in code parameters or transversal logical gates.
We have introduced the basis-independent quantity $k^{\mathrm{tl}}$ to quantify the logical space involved in non-Pauli transversal action.
When $k^{\mathrm{tl}}=k$, we have shown that the CSS representative, obtained from a general stabilizer code by a diagonal Clifford transformation, attains the distance bound imposed by the unchanged pure-$Z$ logical operators.
It therefore has the same $n$ and $k$, at least the original distance, and the same diagonal transversal logical group (see \cref{thm:css_optimality_k_ktl}).
For non-decomposable stabilizer codes with $d\geq2$ and a transversal non-Clifford gate, our normal form gives a common local Clifford basis in which every transversal logical action has a physical representative in $\mathcal{DX}^{\otimes n}$.
A search over products of single-qubit phase rotations and Pauli gates on the CSS representative therefore yields exactly the transversal logical actions available on the non-CSS code.
Furthermore, we have constructed an example with $k^{\mathrm{tl}}<k$ showing that non-CSS codes can exceed CSS parameter bounds while supporting transversal non-Clifford gates.
The full logical action condition is therefore essential.
For non-degenerate codes, \cref{prop:non_degenerate_code} gives a separate distance bound when all local factors of a diagonal transversal gate have the same hierarchy level $\ell\geq2$, extending the transversal $T$ case of Ref.~\cite{Rengaswamy_2020}.
We have also shown that diagonal-Clifford transformations can improve sparsity even when the CSS representative is optimal in the standard parameters $\llbracket n,k,d\rrbracket$.
Whether these reductions translate into lower overall overhead for fault-tolerant quantum computation remains an open question.

Our examples with $k^{\mathrm{tl}}<k$ motivate a quantitative question: how close to full non-Pauli transversal logical action can a non-CSS parameter advantage persist?
In particular, can such an advantage occur for families with growing $k$ and $d$ while $k-k^{\mathrm{tl}}$ remains bounded?
More generally, bounds involving $n$, $k$, $d$, and $k^{\mathrm{tl}}$ could clarify how the CSS-optimality statement changes when the full logical action condition is relaxed.

As observed in Ref.~\cite[App.~C]{Webster2023transversaldiagonal}, the diagonal-Clifford equivalence lets us study the diagonal physical gates of an arbitrary stabilizer code by considering its CSS representative (see also \cref{lem:preserving_transversal_gates}).
On this representative, one can apply existing methods for finding diagonal logical gates~\cite{campsmoreno2026transversalgatesquantumcss,bauer2026findingdiagonallogicalgates} and criteria for realizing them via transversal $Z$-rotations~\cite{Haruna_2026,reddy2026realizinglogicaldiagonalgates}.
Since CSS reduction preserves the pure-$Z$ logical operators, the transversal Singleton bound of Ref.~\cite{prakash2026singletonboundcodestransversal} can constrain the distance of the original code whenever its CSS representative satisfies the theorem's hypotheses.

The extension of this work to other notions of transversality presents several challenges.
For swap-transversal gates, conjugating a qubit permutation by the diagonal Clifford transformation can introduce entangling gates, so swap-transversality need not be preserved.
Block-transversal gates, which couple corresponding qubits of different code blocks, motivate investigating analogous normal forms for groups contained in the multi-qubit Clifford hierarchy and compatible reductions of the underlying codes.
The classification of homogeneous transversal Clifford gates in Ref.~\cite{dasu2025classificationtransversalcliffordgates} and work on Clifford circuits beyond transversality~\cite{albert2026transversalitystructurecliffordcircuits} provide related starting points.
For constant-depth circuits, the present reduction offers no general guarantee of preserving circuit depth or geometric locality, since the diagonal Clifford transformation is unrestricted.
We hope that the framework developed here will help uncover analogous connections between code structure and logical operations under these broader notions of transversality.

\section{Acknowledgements}
The authors thank Kyano Levi, Daniel Miller, and Philippe Faist for stimulating discussions.
In this work, generative AI has been used to assist with writing and literature review, figure preparation, as well as with the formalization and verification of proofs.
The authors take full responsibility for the contents of this work.
We acknowledge funding from BMFTR (RealistiQ, QSolid, MuniQC-Atoms, QuSol, Hybrid++, PasQuops), the Munich Quantum Valley, the Quantum Flagship (Millenion, PasQuans2), Berlin Quantum, the Einstein Foundation (Einstein Research Unit on quantum devices), the European Research Council (DebuQC), the Clusters of Excellence MATH+ and ML4Q, and the DFG (CRC 183, BoLaCo and SPP 2514).

\bibliographystyle{apsrev4-2}
\bibliography{references}
\clearpage
\appendix
\section{Further lemmata and propositions}
In this appendix, we provide a few supporting statements.
\begin{lemma}[A distance-three CSS parameter bound] \label[lemma]{lem:css_bound}
    For any CSS stabilizer code with parameters $\llbracket n,k,\geq3\rrbracket$, it holds that
    \begin{align}
        n\leq 2^{\lfloor r/2\rfloor} + \lceil r/2\rceil-1,\quad r=n-k.
    \end{align}
\end{lemma}
\begin{proof}
    Consider a distance-three CSS code with stabilizer generators $\mathcal{S}_X$ and $\mathcal{S}_Z$ and denote the number of independent generators by $r_X$ and $r_Z$, respectively.
    Choose a set $I\subset [n]$ of $r_X=|I|$ qubits such that $\operatorname{pr}_I(\mathcal{S}_X)$ still has $r_X$ independent generators and let $J=[n]\setminus I$.
    Consequently, no element of $\mathcal{S}_X$ can be supported entirely on $J$.
    
    Now, consider single-qubit $X$-errors $\{X_i:i\in J\}$.
    These must have pairwise distinct syndromes since neither any $X_i$ nor $X_iX_j$ for distinct $i,j\in J$ is an element of $\mathcal{S}_X$ (by the assumption that $\operatorname{pr}_I(\mathcal{S}_X)$ has $r_X$ independent generators).
    Since there are only $2^{r_Z}-1$ non-trivial $r_Z$-bit syndromes which must identify any single-qubit error on qubits $J$, we have
    \begin{align}
        |J|=n-r_X\leq 2^{r_Z} - 1\quad\Longleftrightarrow\quad n\leq 2^{r_Z}+r_X-1.
    \end{align}
    By exchanging $X$ and $Z$ if necessary, we may assume $r_Z\leq r_X$.
    For fixed $r=r_X+r_Z=n-k$, the right-hand side is maximized under the constraint $r_Z\leq r_X$ when $r_Z=\lfloor r/2\rfloor$ and $r_X=\lceil r/2\rceil$ and thus we obtain
    \begin{align}
        n\leq 2^{\lfloor r/2\rfloor} + \lceil r/2\rceil-1.
    \end{align}
    Generalization to $d\geq3$ follows since any such code must also be able to correct at least one error.
\end{proof}

\begin{lemma}[A random diagonal Clifford distance bound]\label[lemma]{lem:random_diagonal_distance}
    Let $\mathcal S$ be a CSS code on $n$ physical qubits with $r_X=\dim H_X$ and $d_Z\geq t$, where $t\geq1$ is an integer.
    If
    \begin{align}
        2^{-r_X}\sum_{w=1}^{t-1}\binom nw3^w<1,
    \end{align}
    then there exists a diagonal Clifford gate $D\in\mathcal{DC}^n$ such that $D\mathcal{S}D^\dagger$ has distance at least $t$.
\end{lemma}
\begin{proof}
    Choose a uniformly random symmetric binary $n\times n$ matrix $M$ and a diagonal Clifford with action
    \begin{align}
        (x,z)\longmapsto(x,z+Mx).
    \end{align}
    This is the symplectic representation of some $D\in\mathcal{DC}^n$.
    A Pauli label $(x,z)$ centralizes the transformed code precisely when
    \begin{align}
        x\in H_Z^\perp,\qquad z+Mx\in H_X^\perp.
    \end{align}
    For fixed $x\neq0$, the vector $Mx$ is uniformly distributed over $\FF_2^n$.
    Indeed, the linear map $M\mapsto Mx$ from the symmetric matrices to $\FF_2^n$ is surjective: if $x_i=1$, the entries $M_{ji}=M_{ij}$ for $j\neq i$ can set every component except $i$, and $M_{ii}$ can then set the remaining component.
    Therefore any fixed Pauli with nonzero $X$ support centralizes the transformed code with probability either zero or $2^{-r_X}$.

    There are at most $\binom nw3^w$ Pauli labels of weight $w$ with nonzero $X$ support.
    The union bound and the assumption imply the existence of $M$ for which no such Pauli of weight below $t$ is in the normalizer, even as a stabilizer.
    Pure-$Z$ logical operators are unchanged and already have weight at least $t$.
    Thus the transformed distance is at least $t$.
\end{proof}

\begin{proposition}[Distance gain for the rectangular color code]\label[proposition]{prop:488torus_distance}
    Let $\mathcal{S}'_{L,M}$ be the code defined in \cref{eg:488torus}.
    For integers $M>L>8$, there exists a diagonal Clifford gate $D\in\mathcal{DC}^n$ such that the code $D\mathcal{S}'_{L,M}D^\dagger$ has parameters $\llbracket8LM,2,2M\rrbracket$.
\end{proposition}
\begin{proof}
    Put $n=8LM$ and $t=2M$.
    The original color code is a self-dual CSS code with $k=4$, hence $r_X=(n-4)/2=4LM-2$.
    Adding two independent $Z$ logical generators does not change $r_X$.
    By \cref{eg:488torus}, the restricted code has $d_Z=2M=t$.

    Let $h_2(p)=-p\log_2p-(1-p)\log_2(1-p)$ and $\delta=t/n=1/(4L)\leq1/36$.
    The binary Hamming-ball bound gives
    \begin{align}
        \sum_{w=1}^{t-1}\binom nw3^w
          &\leq 2^{n[h_2(\delta)+\delta\log_2 3]}\\
          &<2^{n/4},
    \end{align}
    since $h_2(p)+p\log_2 3$ is increasing on this interval and its value at $p=1/36$ is less than $1/4$.
    Hence the left-hand side of the condition in \cref{lem:random_diagonal_distance} is less than $2^{-n/4+2}<1$.
    The union bound in the proof of \cref{lem:random_diagonal_distance} therefore yields distance at least $2M$ with probability greater than $1-2^{-n/4+2}$ for a uniformly random symmetric shear.
    Its unchanged minimum-weight pure-$Z$ logical representative gives the matching upper bound $d\leq d_Z=2M$.
\end{proof}
The probabilistic argument in \cref{lem:random_diagonal_distance} is closely related to the random-graph argument of Ref.~\cite{aswanth2026liftingnkdbinarylinear}.
 
\section{Additional developments in improving sparsity} \label[appendix]{app:add_sparsity}
In this appendix, we give further examples of diagonal-Clifford transformations that yield sparser stabilizer generating sets.
Let us start by considering the auxiliary state employed in \cref{eg:sparsity_improvement}.
\begin{lemma}[Sparsity improvement in stabilizer states] \label[lemma]{lem:sparsity_auxiliary}
    For odd $m\geq 5$, consider the stabilizer states with groups
    \begin{align}
        \mathcal{A}=\big\langle \{X_jX_{j+1}\}_{j=1}^{m}, Z^{\otimes m}\big\rangle,
        \quad
        \mathcal{A}'=\big\langle \{-Z_jX_{j-1}X_{j+1}\}_{j=1}^{m}\big\rangle,
    \end{align}
    with indices modulo $m$.
    Both stabilizer groups are diagonal-Clifford equivalent and their sparsity parameters are
    \begin{align}
        \min_{\langle G\rangle=\mathcal{A}}\max\{\omega(G),q(G)\} &= m,\notag\\
        \min_{\langle G'\rangle=\mathcal{A}'}\max\{\omega(G'),q(G')\} &= 3.
    \end{align}
    In particular, the sparsity of $\mathcal{A}$ is unbounded as $m$ grows.
\end{lemma}
\begin{proof}
    Let $B$ be the adjacency matrix of the $m$-cycle and $J$ the all-ones matrix over $\FF_2$.
    For odd $m$, $\ker B=\langle\mathbf{1}\rangle$ by the recurrence $x_{j-1}=x_{j+1}$, so $B+J$ is invertible and fixes $\mathbf{1}$.
    The checks $X_{j-1}X_{j+1}Z^{\otimes m}$ generate $\mathcal{A}$ since their binary check matrix has rank $m$ by invertibility of $B+J$.
    With $M=(B+J)^{-1}$, the diagonal Clifford action of \cref{sec:dge} gives
    \begin{align}
        \begin{pmatrix}I&0\\M&I\end{pmatrix}
        \begin{pmatrix}B\\J\end{pmatrix}
        =\begin{pmatrix}B\\I\end{pmatrix},
    \end{align}
    since $MJ=J$. The right-hand side is the binary check matrix of $\mathcal{A}'$.
    The $\sgate$ and $\CZ$ realization of the circulant matrix $M$ commutes with cyclic shifts, so the generator images agree with those of $\mathcal{A}'$ up to a common sign.
    Both sets of checks multiply to $Z^{\otimes m}$, with one anticommutation per cycle edge canceling the minus signs in $\mathcal{A}'$.
    The diagonal Clifford fixes this product, so the common sign is positive for odd $m$.

    Every generating set of $\mathcal{A}$ needs a weight-$m$ check with nonzero $Z$ component and has total weight at least $m+2(m-1)$.
    In $\mathcal A'$, the $Z$ component of a product records exactly which generators occur.
    A single generator has weight three.
    For two generators, at least one site outside the pair is adjacent to exactly one of their sites, since a cycle of length $m\geq5$ has no pair with identical neighbors outside the pair.
    The product thus has an additional $X$ on that site.
    Products of three or more generators already have weight at least three from their $Z$ component.
    Since $\mathcal A'$ has rank $m$, averaging over the $m$ sites gives $q\geq3$. For $\mathcal A$, the preceding total-weight bound gives $q\geq\lceil(3m-2)/m\rceil=3$. The cyclic generators $X_jX_{j+1}$ together with $Z^{\otimes m}$ attain degree three for $\mathcal A$, as do the displayed generators for $\mathcal A'$.
\end{proof}
Using this auxiliary state, we may also prove the following more general statement.
\begin{proposition}[Diagonal-Clifford equivalence to good qLDPC codes] \label[proposition]{prop:creating_qldpc_codes}
    There exists a family of good non-qLDPC CSS codes that is memberwise diagonal-Clifford equivalent to a family of good qLDPC non-CSS codes.
\end{proposition}
\begin{proof}
    Take a family of good qLDPC CSS codes $\{\mathcal{S}_i\}$ on $n_i$ qubits~\cite{panteleev2022asymptoticallygoodquantumlocally} and tensor each with $\mathcal{A}_i$ from \cref{lem:sparsity_auxiliary}, choosing odd $m_i\geq 5$ with $m_i\to\infty$ and $m_i=O(n_i)$.
    The resulting CSS family remains good since $k_i$ and $d_i$ are unchanged, and restriction to the auxiliary qubits gives $\omega(\mathcal{S}_i\otimes\mathcal{A}_i)\geq m_i\to\infty$.
    By the lemma, this family is memberwise diagonal-Clifford equivalent to the good qLDPC non-CSS family $\{\mathcal{S}_i\otimes\mathcal{A}_i'\}$.
\end{proof}
This establishes the possibility of asymptotic improvements in sparsity using the diagonal-Clifford transformation, although this construction is impractical.
Still, it motivates the practical research question of which codes or code families admit sparser generating sets.
Next, we give an example of a family where this can be achieved.
\begin{example}[Sparsity improvement for generalized Shor codes]
    Let $\{C_i\}$ with $C_i=\ker H_i$ be an asymptotically good family of binary LDPC codes~\cite{sipser1996expandercodes} with parameters $[n_i,k_i,d_i]$, where $k_i>0$ and $d_i\geq 2$.
    Take $H_i$ to have full row rank $r_i=n_i-k_i$ and bounded row and column weights, and let $G_i$ be a generator matrix of $C_i$.
    The generalized Shor code $\mathcal{S}_i$ obtained from two copies of $C_i$ has CSS check matrices~\cite{tillich2014quantum}
    \begin{align}
        H_i^{(X)}=I_{n_i}\otimes H_i,\qquad
        H_i^{(Z)}=H_i\otimes G_i.
    \end{align}
    As in Ref.~\cite[Sec.~3.2.1]{Quintavalle2023partitioningqubits}, define the symmetric matrix $A_i=H_i^T H_i$.
    It has kernel $C_i$ because $H_i^T$ is injective, so its row span is $C_i^\perp$.
    The symmetric product code $\mathcal{S}'_i$ of Ref.~\cite[Theorem~1]{Kovalev_2012} has check matrix
    \begin{align}
        \bigl[\,I_{n_i}\otimes A_i \mid A_i\otimes I_{n_i}\,\bigr].
    \end{align}
    The parameter formulas in Refs.~\cite{Kovalev_2012,tillich2014quantum} give $\llbracket n_i^2,k_i^2,d_i\rrbracket$ for both codes.

    With $V_i=\FF_2^{n_i}$, the $X$-projection of $\mathcal{S}'_i$ is $V_i\otimes C_i^\perp$.
    The row combinations with zero $X$ component have coefficient vectors in $V_i\otimes C_i$ and produce the pure-$Z$ space $C_i^\perp\otimes C_i$.
    To implement the CSS reduction of \cref{prop:css_reduction}, take a right inverse $L_i$ of $H_i$ and put $B_i=L_iL_i^T$.
    Then $A_iB_iA_i=H_i^T(H_iL_i)(H_iL_i)^TH_i=A_i$. The shear $A_i\otimes B_i$ of the diagonal Clifford $D_i$ changes the $Z$ block to $A_i\otimes(I_{n_i}+A_iB_i)$.
    Its rows lie in $C_i^\perp\otimes C_i$: the rows of $A_i$ span $C_i^\perp$, and $(I_{n_i}+A_iB_i)A_i=0$.
    The shear fixes every pure-$Z$ stabilizer, so the residual $Z$ components can be canceled by stabilizer row operations.
    This yields the two CSS check spaces of $\mathcal{S}_i$, and we choose the stabilizer signs so that $\mathcal{S}'_i=D_i^\dagger\mathcal{S}_iD_i$.

    Every generating set of $\mathcal{S}_i$ contains at least $r_i k_i$ generators with a nonzero $Z$ component, since these components span $C_i^\perp\otimes C_i$.
    Each such generator has weight at least $d_i$ because some length-$n_i$ block of its $Z$ component is a nonzero word of $C_i$.
    This provides the bound $\omega(\mathcal S_i)\geq d_i$ even for generating sets containing mixed checks.
    Counting generator--qubit incidences in any generating set $G$ gives $n_i^2 q(G)\geq\sum_{g\in G}\mathrm{wt}(g)\geq r_i k_i d_i$, hence $q(\mathcal S_i)\geq r_i k_i d_i/n_i^2$.
    The displayed CSS checks have row and column weights $\mathcal{O}(n_i)$.
    The check matrix of $\mathcal{S}'_i$ has bounded row and column weights because $A_i$ inherits both bounds from $H_i$.
    By asymptotic goodness and the classical Singleton bound, $k_i,d_i,r_i=\Theta(n_i)$.
    Thus, with $n=n_i^2$,
    \begin{align}
        \min_{\langle G\rangle=\mathcal{S}_i}\max\{\omega(G),q(G)\}&=\Theta(\sqrt{n}),\\
        \min_{\langle G'\rangle=\mathcal{S}'_i}\max\{\omega(G'),q(G')\}&=\mathcal{O}(1).
    \end{align}
    Hence $\{\mathcal{S}'_i\}$ is a qLDPC family with distance $\Theta(\sqrt{n})$.

    The Pauli-$X$ factor of a gate in $\hat{\mathcal{T}}_{\mathcal{S}_i}^D$ translates the computational-basis support $(C_i^\perp\otimes C_i)^\perp$ into itself and therefore acts as a logical Pauli.
    Its diagonal factor $\bigotimes_{a,b} Z(\theta_{ab})$ has constant phase on each coset of $V_i\otimes C_i^\perp$ in this support.
    Let $\mathbf{e}_j$ denote the $j$-th coordinate vector.
    For $(a,b)\in[n_i]^2$ with $c_a=1$ for some $\mathbf{c}\in C_i$, choose $\mathbf{h}\in C_i^\perp$ with $h_b=1$.
    Such an $\mathbf h$ exists for every $b$: otherwise $\mathbf e_b\in(C_i^\perp)^\perp=C_i$, contradicting $d_i\geq2$.
    In order to proceed, we set 
    \begin{align}
        f(x)=\exp\left(\iu\sum_{j,l}\theta_{j,l}x_{j,l}\right)
    \end{align}
    for the diagonal phase. With $s=\mathbf e_a\otimes\mathbf h$ and $v=\mathbf c\otimes\mathbf e_b$, coset invariance gives $f(s)=f(0)=1$ and $f(v+s)=f(v)$.
    The binary sum $v+s$ cancels the sole common entry $(a,b)$,  so that $1=f(v+s)/(f(v)f(s))=\exp(-2\iu\theta_{a,b})$.
    The equality $(C_i^\perp\otimes C_i)^\perp=(C_i\otimes V_i)+(V_i\otimes C_i^\perp)$ gives a representative in $C_i\otimes V_i$ for every coset.
    On every row $a$ in the support of $C_i$, write $\theta_{a,b}=\pi t_{a,b}\pmod{2\pi}$ with  $t_{a,b}\in\FF_2$.
    Set $t_{a,b}=0$ on the remaining rows, where every representative $v\in C_i\otimes V_i$ vanishes.
    Then $f(v)=(-1)^{t\cdot v}$. This character is trivial on $(C_i\otimes V_i)\cap(V_i\otimes C_i^\perp)$ by coset invariance.
    It therefore defines a character on the logical cosets and acts as a logical $Z$ Pauli in the CSS coset basis.
    Hence $k^\text{tl}(\mathcal{S}_i)=0$, and $k^\text{tl}(\mathcal{S}'_i)=0$ by \cref{prop:dtl_ktl_diagonal_transformation}.
\end{example}

\end{document}